\pdfoutput=1
\documentclass[10pt,journal]{IEEEtran}

\usepackage{amsmath,amssymb,amsfonts,bm}
\usepackage{amsthm}
\usepackage{mathtools}
\usepackage{booktabs}
\usepackage{array}
\usepackage{graphicx}
\usepackage{xcolor}
\usepackage{tikz}
\usetikzlibrary{arrows.meta,positioning}
\usepackage{microtype}
\usepackage{cite}
\usepackage[nohyperlinks]{acronym}
\usepackage[hidelinks]{hyperref}

\theoremstyle{plain}
\newtheorem{theorem}{Theorem}
\newtheorem{lemma}{Lemma}
\newtheorem{corollary}{Corollary}
\theoremstyle{definition}
\newtheorem{assumption}{A}
\theoremstyle{remark}
\newtheorem{remark}{Remark}

\newcommand{\E}{\mathbb{E}}
\newcommand{\C}{\mathbb{C}}
\newcommand{\R}{\mathbb{R}}

\newcommand{\diag}{\operatorname{diag}}
\newcommand{\rank}{\operatorname{rank}}
\newcommand{\tr}{\operatorname{tr}}
\newcommand{\Var}{\operatorname{Var}}
\newcommand{\sinc}{\operatorname{sinc}}
\newcommand{\vct}[1]{\boldsymbol{#1}}
\newcommand{\mat}[1]{\mathbf{#1}}
\newcommand{\ind}{\mathbf{1}}

\newcommand{\CN}{\mathcal{CN}}

\newcommand{\pdist}{\vct{p}}
\newcommand{\pu}{\vct{p}_u}
\newcommand{\qdist}{\vct{q}}
\newcommand{\qdisti}{\vct{q}_i}
\newcommand{\Rf}{\mat{R}_f}
\newcommand{\Ch}{\mat{C}_h}
\newcommand{\Ph}{\mat{P}_h}

\acrodef{AMGM}[AM--GM]{arithmetic mean--geometric mean}
\acrodef{BER}{bit error rate}
\acrodef{CP}{cyclic prefix}
\acrodef{DFT}{discrete Fourier transform}
\acrodef{DFTSOFDM}[DFT-s-OFDM]{discrete-Fourier-transform-spread orthogonal frequency-division multiplexing}
\acrodef{FR1}{Frequency Range 1}
\acrodef{GPP}[3GPP]{3rd Generation Partnership Project}
\acrodef{ICI}{intercarrier interference}
\acrodef{IID}[i.i.d.]{independent and identically distributed}
\acrodef{ISI}{intersymbol interference}
\acrodef{MGF}{moment-generating function}
\acrodef{MIMO}{multiple-input multiple-output}
\acrodef{ML}{maximum-likelihood}
\acrodef{MMSE}{minimum mean-square error}
\acrodef{NCR}{network-controlled repeater}
\acrodef{NR}{New Radio}
\acrodef{OFDM}{orthogonal frequency-division multiplexing}
\acrodef{PDP}{power delay profile}
\acrodef{PEP}{pairwise error probability}
\acrodef{PMF}{probability mass function}
\acrodef{QAM}{quadrature amplitude modulation}
\acrodef{RMS}{root-mean-square}
\acrodef{SCS}{subcarrier spacing}
\acrodef{SNR}{signal-to-noise ratio}
\acrodef{UE}{user equipment}
\acrodef{US}{uncorrelated scattering}

\allowdisplaybreaks

\begin{document}
\setlength{\emergencystretch}{2em}

\title{Frequency-Diversity Potential of Repeater-Assisted Wideband Channels: A Theoretical Analysis}

\author{Hiroki Iimori, Yuto Hama, and Koji Ishibashi
\thanks{This work has been submitted to the IEEE for possible publication.
Copyright may be transferred without notice, after which this version may no
longer be accessible.}
\thanks{Hiroki Iimori and Yuto Hama are with Ericsson Research, Ericsson Japan,
Yokohama 220-0012, Japan (e-mail: hiroki.iimori@ericsson.com,
yuto.hama@ericsson.com).}
\thanks{Koji Ishibashi is with The University of Electro-Communications,
Chofu, Tokyo 182-8585, Japan (e-mail: koji@awcc.uec.ac.jp).}}

\maketitle

\begin{abstract}
Idealized transparent in-band repeaters act as delayed active scatterers: each repeater adds a
two-hop channel component at a controllable processing delay and can therefore
deposit power in previously empty delay taps. We isolate this frequency-diversity
mechanism by holding the total average received power fixed. First, the composite
\ac{PDP} is the power-weighted sum of the direct and repeater
\acp{PDP}; repeater delay separation increases its \ac{RMS} delay spread relative to an
aligned baseline and narrows the local coherence bandwidth. Second, under
uncorrelated scattering, the frequency-covariance rank equals the number of
occupied delay taps, up to the observed-band and \ac{CP} limits.
Hence every newly occupied tap adds one available frequency-diversity mode until
the \acs{CP} window is full and the number of available covariance modes saturates. For
fixed support, total power, allocation, and an error event attaining the full
support rank, equal power across the
occupied taps uniquely maximizes the Gaussian-benchmark product of nonzero
event-weighted covariance eigenvalues. Third, for independent random repeater
placements, we derive the expected occupied support for fixed and Poisson repeater
counts and its variance for the fixed-count model, including an exact \acs{CP}-feasible
non-wrapping interval specialization; the variance turns the mean into
lower-tail guarantees that complement the worst admissible placement. Whether the
covariance rank is attained as an error-probability diversity order is
established separately for an
equivalent Gaussian benchmark; the exact physical cascaded-Rayleigh exponent is
not claimed. Finally, we identify which conclusions survive fractional
delays.
\end{abstract}

\begin{IEEEkeywords}
Wideband repeaters, frequency correlation, \acl{PDP}, frequency
covariance, \acs{RMS} delay spread, frequency diversity.
\end{IEEEkeywords}

\acresetall

\section{Introduction}
\label{sec:intro}

Repeater-assisted cellular massive \ac{MIMO} has emerged as a pragmatic
route toward some of the coverage and macro-diversity benefits of distributed
\acs{MIMO}, without requiring a fully
distributed fronthaul, processing, clock, and phase-synchronization fabric
\cite{SaraComMag25}. Beyond its conventional role as a coverage amplifier,
however, a transparent in-band repeater has an additional channel-shaping effect:
its propagation and processing delays insert delayed components into the
effective channel. These components can reshape the \ac{PDP},
alter frequency correlation, and create additional frequency-covariance modes.
A repeater can therefore act not only as a spatial coverage device, but also as a
controllable delay-domain element without generating an independently encoded
data stream, in contrast to decode-and-forward cooperative relaying
\cite{Laneman2004}.

Existing studies have considered repeater gain, resource allocation, and
activation~\cite{Iimori2023GLOBECOM,Vu2025RSMA,Topal2025RA_MIMO,Le2025ARRNOMA};
duplex, interference, and massive-\acs{MIMO} operation
\cite{Andersson2026DynamicTDD,Mohammadi_FD_RA}; sensing, swarm interaction, and
stability~\cite{Jopanya2025SWARM,Chowdhury2026DualAntenna,Bai2026RepeaterSwarm};
and reciprocity calibration~\cite{Larsson2024,Hara2026Calibration}. These works
establish important spatial, control, and implementation principles, but do not
give general delay-domain conditions under which repeater-created paths reduce
frequency correlation or enlarge the available channel dimension. \ac{NR} work on
in-band repeaters, including the \ac{GPP} Release~18 study of network-controlled
repeaters~\cite{3GPP38867}, provides timely deployment motivation, but the present
work is not an \ac{NCR} standards or implementation analysis.

Our conference study~\cite{IimoriPIMRC25} showed that repeaters improve
performance at finite \ac{SNR} for uncoded \ac{DFTSOFDM} with one-tap \ac{MMSE} frequency-domain
equalization using receiver-matched semi-analytic \ac{BER} and waveform-level Monte
Carlo simulation. That result established the frequency-diversity phenomenon for
a particular waveform and receiver, but did not isolate the channel properties
governing it. In particular, \acs{BER} evidence alone does not determine when a new
repeater increases delay spread, creates a new algebraic channel mode, or merely
redistributes power among modes that already exist.

The present work develops a waveform-independent account of these mechanisms and
separates three properties that are often conflated. Under uncorrelated
scattering, the dispersion of branch centroids controls the near-origin curvature
of frequency correlation~\cite{Bello1963,ProakisSalehi,TseViswanath}; the set of
occupied delay bins controls the algebraic frequency-covariance rank; and the
power balance over a fixed support controls the coding gain of an equivalent
Gaussian benchmark. Here, as in the rank--determinant criterion of space--time
coding~\cite{Tarokh1998}, the rank of the error-event-weighted frequency covariance
sets the high-\acs{SNR} slope of the error probability (the diversity order), whereas
the product of its nonzero eigenvalues sets the horizontal \acs{SNR} offset of that
curve at a given slope (the coding gain). These distinctions have direct
consequences: adding a repeater need not increase \ac{RMS} delay spread, adding power
to an already occupied delay bin need not increase rank, and channels with the
same support and rank can have different coding gains. Random repeater placement
introduces a further question: how rapidly does the finite \ac{CP}
window become occupied, and with what deployment variability?

Building on the conference study, we establish three theorem-level results.
\begin{enumerate}
\item \textbf{\acs{PDP} reshaping and local decorrelation
(Theorem~\ref{thm:1}).} We decompose the composite \acs{RMS} delay spread, derive the
exact variance change caused by one added branch, and give the
necessary-and-sufficient centroid-separation condition for increasing it. The
result makes the local coherence-bandwidth scaling $B_c\sim1/\sigma_T$ precise,
where $B_c$ is the coherence bandwidth and $\sigma_T$ is the \acs{RMS} delay spread
(in seconds) of the composite \acs{PDP}.
\item \textbf{Covariance modes and Gaussian benchmark
(Theorem~\ref{thm:2} and Corollary~\ref{cor:flat}).} We show that occupied delay
support determines frequency-covariance rank, identify the exact new-bin
condition for a strict increase, and establish the \acs{CP}-window ceiling. A separate
Gaussian result gives the event-wise attainability condition and proves that
equal tap power maximizes the eigenvalue product on a fixed support
for events attaining the full support rank.
\item \textbf{Random support filling
(Theorem~\ref{thm:3}).} We derive the expected occupied support for fixed and
Poisson repeater counts, an exact \acs{CP}-feasible non-wrapping interval
specialization, and the fixed-count deployment variance. We use this variance to derive lower-tail guarantees on the random rank (Remark~\ref{rem:tail}).
\end{enumerate}
We further delineate which conclusions survive fractional delays
(Remark~\ref{rem:fracdelay}).
Together, the results identify repeater delay, occupied support, and tap-power
balance as distinct design variables. They also expose the \acs{CP}'s dual role: it
preserves \ac{OFDM} orthogonality and imposes a hard ceiling on the available
frequency-covariance dimension.

All comparisons preserve the total average effective-channel power, so the
reported changes arise from \acs{PDP} structure rather than a trivial increase in
received \acs{SNR}. The \acs{PDP}, correlation, and covariance-rank results assume
\acs{CP}-feasible integer delays and uncorrelated delay taps. Covariance rank measures
the number of algebraically available frequency modes, not a universally achieved
physical diversity order; equality with an operational diversity order is stated
only for the equivalent-Gaussian benchmark and signaling condition. The diversity
exponent of the physical cascaded-Rayleigh channel is not derived.

\subsubsection*{Notation} Boldface lowercase and uppercase denote vectors and matrices;
$(\cdot)^{\!\top}$, $(\cdot)^{\!H}$, and $(\cdot)^{*}$ denote transpose, Hermitian
transpose, and conjugate; $\ind_{\mathcal{A}}$ is the indicator of a set
$\mathcal{A}$ and $|\mathcal{A}|$ its cardinality; $\rank(\cdot)$, $\tr(\cdot)$,
$\diag(\cdot)$ are the rank, trace, and diagonal operators; $\E[\cdot]$ denotes
expectation; $(x*y)[\ell]\triangleq\sum_m x[m]\,y[\ell-m]$ denotes discrete linear
convolution; and, for a random tap sequence $x[\ell]$,
$\operatorname{supp}(x)\triangleq\{\ell:\E[|x[\ell]|^2]>0\}$ is the set of tap
indices with nonzero average power. We use
$A \doteq B$ for exponential equality in the standard diversity-order sense
\cite{ZhengTse2003},
$\lim_{\gamma\to\infty}\log A/\log\gamma=\lim_{\gamma\to\infty}\log B/\log\gamma$.
Throughout, $N$ denotes the \acs{OFDM} \ac{DFT} size; the $N$-point waveform
\acs{DFT} matrix $\mat F_N\in\C^{N\times N}$ is unitary, with entries
$[\mat F_N]_{k\ell}=N^{-1/2}e^{-j2\pi k\ell/N}$ for
$k,\ell\in\{0,\dots,N-1\}$. The physical subcarrier
channel gain is the circular-convolution eigenvalue
$h_k=\sqrt N[\mat F_N\vct h_N]_k$, so its delay-to-frequency map has no
$N^{-1/2}$ factor. The normalized \acs{PDP} induces a delay-tap index $D$ in samples, whose \acs{RMS}
delay spread is $\sigma_D$; physical units follow via $T=DT_s$,
$\Delta f=\nu/T_s$, $\mu_T=T_s\E[D]$, and $\sigma_T=T_s\sigma_D$, where
$\nu=\Delta k/N$ is in cycles/sample. We use the normalized cardinal sine
$\sinc(x)=\sin(\pi x)/(\pi x)$. A \acs{PDP} is written as a boldface vector
($\pu,\pdist,\qdist,\qdisti$), with plain-italic entries denoting its value at
bin $\ell$. Only a normalized \acs{PDP} is a probability vector (e.g.\
$\sum_\ell p[\ell]=1$); $\pu$ retains absolute per-bin powers.
Table~\ref{tab:notation} collects the recurring symbols.

\section{System Model}
\label{sec:sysmodel}

We study a repeater-assisted wideband link and characterize the second-order
frequency structure of its effective channel. The covariance and
rank statements below are properties of the channel's delay--frequency structure
and are therefore waveform-independent; operational (error-probability) diversity
is treated separately, under an explicit Gaussian benchmark and a signaling
condition.

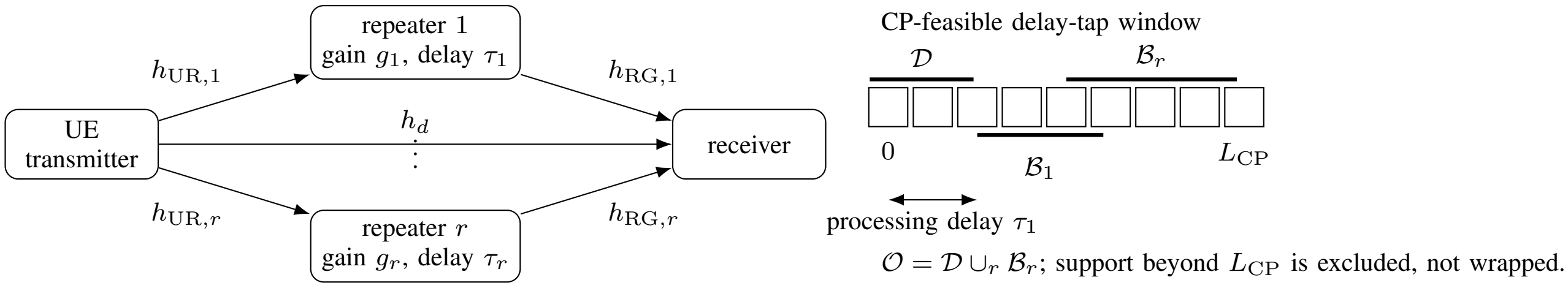
\begin{figure*}[t]
\centering
\begin{tikzpicture}[
  >=Latex,
  block/.style={draw,rounded corners,minimum width=1.65cm,minimum height=0.75cm,
                align=center},
  tap/.style={draw,minimum width=0.42cm,minimum height=0.42cm},
  font=\footnotesize
]
  \node[block] (ue) at (0,1.35) {\acs{UE}\\transmitter};
  \node[block] (rx) at (7.2,1.35) {receiver};
  \node[block] (rep1) at (3.6,2.45) {repeater $1$\\gain $g_1$, delay $\tau_1$};
  \node[block] (repr) at (3.6,0.25) {repeater $r$\\gain $g_r$, delay $\tau_r$};
  \draw[->] (ue) -- node[above] {$h_d$} (rx);
  \draw[->] (ue) -- node[above left] {$h_{\mathrm{UR},1}$} (rep1);
  \draw[->] (rep1) -- node[above right] {$h_{\mathrm{RG},1}$} (rx);
  \draw[->] (ue) -- node[below left] {$h_{\mathrm{UR},r}$} (repr);
  \draw[->] (repr) -- node[below right] {$h_{\mathrm{RG},r}$} (rx);
  \node at (3.6,1.35) {$\vdots$};

  \node[anchor=west] at (8.5,2.65) {\acs{CP}-feasible delay-tap window};
  \foreach \x in {0,...,8}
    \node[tap] at ({8.7+0.48*\x},1.75) {};
  \node[below] at (8.7,1.49) {$0$};
  \node[below] at (12.54,1.49) {$L_{\mathrm{CP}}$};
  \draw[very thick] (8.5,2.05) -- (9.62,2.05)
    node[midway,above] {$\mathcal D$};
  \draw[very thick] (9.66,1.45) -- (11.02,1.45)
    node[midway,below=3pt] {$\mathcal B_1$};
  \draw[very thick] (10.62,2.05) -- (12.46,2.05)
    node[midway,above] {$\mathcal B_r$};
  \draw[<->] (9.66,0.75) -- node[below] {processing delay $\tau_1$} (8.7,0.75);
  \node[align=center,anchor=west] at (8.5,0.05)
    {$\mathcal O=\mathcal D\cup_r\mathcal B_r$; support beyond
     $L_{\mathrm{CP}}$ is excluded, not wrapped.};
\end{tikzpicture}
\caption{Repeater-assisted wideband link and its sampled delay support. Each
repeater contributes the cascade
$h_{\mathrm{UR},r}*h_{\mathrm{RG},r}$ shifted by its processing delay $\tau_r$.
The direct and repeater supports must remain inside the \acs{CP} window; newly occupied
delay taps add frequency-covariance modes under uncorrelated scattering.}
\label{fig:system}
\end{figure*}

\subsection{Repeater-assisted effective channel}
Consider an \acs{OFDM} link with \acs{DFT} size $N$ (i.e., $N$ subcarriers per
symbol) observed over a band of $M$ frequency samples (the observed
subcarriers introduced below) with a time-domain \acs{CP}-feasible window
(\acs{CP} budget) spanning
\begin{equation}
  W\triangleq L_{\mathrm{CP}}+1\le M\le N
  \label{eq:operatingregime}
\end{equation}
delay bins.

The effective discrete-time channel comprises a direct branch, indexed by
$i=0$, and $R$ repeater branches, indexed by $i=r\in\{1,\dots,R\}$, acting
as active scatterers. Let $h_d[\ell]$ denote the direct \ac{UE}$\to$receiver
impulse response, and let $h_{\mathrm{UR},r}[\ell]$ and $h_{\mathrm{RG},r}[\ell]$
denote the \acs{UE}$\to$repeater-$r$ and repeater-$r\to$receiver impulse responses,
respectively. The two-hop cascade of repeater $r$ is their linear convolution,
\begin{equation}
  h_{c,r}[\ell]\triangleq
  \big(h_{\mathrm{UR},r}*h_{\mathrm{RG},r}\big)[\ell]
  =\sum_{m}h_{\mathrm{UR},r}[m]\,h_{\mathrm{RG},r}[\ell-m].
  \label{eq:cascade}
\end{equation}
We define the branch impulse responses as
\begin{equation}
  b_0[\ell]=h_d[\ell],\qquad b_r[\ell]=h_{c,r}[\ell-\tau_r],
  \label{eq:branches}
\end{equation}
i.e.\ branch $r$ is the two-hop cascade delayed by an integer processing delay
$\tau_r$.

The
integer-tap grid is the standard sampled \acs{CP}-\acs{OFDM} idealization and makes
resolvable occupied taps explicit; fractional-delay pulse shaping is discussed
separately in Section~\ref{sec:discussion}, where Remark~\ref{rem:fracdelay}
examines which conclusions survive non-integer delays. The effective impulse
response is
\begin{equation}
  h[\ell;\vct{\tau}]
  = \alpha\sum_{i=0}^{R}\beta_i\, b_i[\ell],
  \qquad \vct{\tau}=[\tau_1,\dots,\tau_R]^{\!\top},
  \label{eq:heff}
\end{equation}
where $\beta_i\ge0$ is the amplitude gain applied to branch $i$, namely
$\beta_0=1$ for the direct branch and $\beta_r=g_r$ for repeater $r$, and
$\alpha>0$ is a normalization constant specified in \eqref{eq:alpha} below.

Here $g_r\ge0$ denotes the repeater gain magnitude; any constant branch phase is
absorbed into $b_r[\ell]$ without affecting the \acs{PDP} or the covariance
rank.
We adopt the ensemble (average-energy) normalization convention
\begin{equation}
  \Pi_i\triangleq\sum_{\ell}\E[|b_i[\ell]|^2]=1\ \ \forall i,
  \qquad
  \E[b_i[\ell]b_j^*[m]]=0\ \ (i\ne j),
  \label{eq:branchnorm}
\end{equation}
i.e.\ unit average energy per branch (not per-realization normalization)
together with mutual branch uncorrelatedness, which models repeaters with
distinct propagation geometries and independently scattered paths.

Let $\vct h_W\triangleq[h[0],\dots,h[W-1]]^{\!\top}\in\C^{W}$ collect the
effective taps \eqref{eq:heff} over the \acs{CP} window $\{0,\dots,L_{\mathrm{CP}}\}$,
where the dependence on $\vct\tau$ is suppressed. Under
\eqref{eq:branchnorm},
$\E[\|\vct h_W\|^2]=\sum_\ell\E[|h[\ell]|^2]=\alpha^2\sum_i|\beta_i|^2$, so
\begin{equation}
  \alpha=\Big(1+\textstyle\sum_{r=1}^{R}g_r^2\Big)^{-1/2}
  \label{eq:alpha}
\end{equation}
fixes the average received power regardless of $R$; any change then reflects a
reshaping of the delay profile, not added energy.

This controlled ablation
isolates frequency diversity from the separate, familiar link-budget gain of
added repeater power. If unequal branch energies $\Pi_i$ (defined as in
\eqref{eq:branchnorm} but without the unit constraint) are physically required,
one instead sets
$\alpha^2=\Pi_{\mathrm{target}}/(\Pi_0+\sum_r g_r^2\Pi_r)$, where
$\Pi_{\mathrm{target}}$ denotes the prescribed total average received energy
$\E[\|\vct h_W\|^2]$ of the effective channel; we use the unit-power
convention throughout.

The complete direct-plus-repeater response is required to lie inside the \acs{CP}
window $\{0,\dots,L_{\mathrm{CP}}\}$. In particular, if the unshifted cascade of
repeater branch $r$ has width $w_r$ (i.e., $\operatorname{supp}(h_{c,r})
\subseteq\{0,\dots,w_r-1\}$ with taps $0$ and $w_r-1$ both in the support)
and begins at processing delay $\tau_r$, then
\begin{equation}
  \operatorname{supp}(b_r)
  \subseteq\{\tau_r,\dots,\tau_r+w_r-1\},\qquad
  \tau_r+w_r-1\le L_{\mathrm{CP}}.
  \label{eq:cpbranch}
\end{equation}

Here $\operatorname{supp}(b_r)$ is the set of tap indices at which $b_r$ has
nonzero average power (see Notation). Inclusion, rather than equality, allows
interior taps with zero power; equality holds whenever the cascade has no interior
power gaps, e.g., when both hops have contiguous \acsp{PDP}, because the cascade
\acs{PDP} is then their convolution (Remark~\ref{rem:cascadeus}). We denote the
direct and repeater tap supports by
$\mathcal D\triangleq\operatorname{supp}(b_0)$ and
$\mathcal B_r\triangleq\operatorname{supp}(b_r)$, $r=1,\dots,R$. Under
Assumption~\ref{as:norm} below and $g_r>0$, the composite tap power is the
weighted sum of the branch tap powers (cf.~\eqref{eq:compositeus}), so the set of
occupied delay taps is
$\mathcal O\triangleq\{\ell:p_u[\ell]>0\}=\mathcal D\cup\bigcup_{r=1}^{R}\mathcal B_r$.
The interval model used in Section~\ref{sec:thm3} corresponds to equality in
\eqref{eq:cpbranch}.

The direct response obeys the same window containment. This condition makes \acs{CP}
removal convert the complete linear convolution into circular convolution and
thereby validates the diagonal frequency-domain representation in
\eqref{eq:hf}. Channels extending
beyond the \acs{CP}, together with their resulting \ac{ISI} and \ac{ICI}, are
outside the paper's scope.

\subsection{Delay--frequency representation}
\label{sec:delayfreq}
With the tap vector $\vct h_W$ defined above, let
$\mathcal{S}=\{k_0,\dots,k_0+M-1\}$ index the contiguous observed band ($M\le N$),
where $k_0\in\{0,\dots,N-M\}$ is the index of the first (lowest-frequency)
observed subcarrier. With
unitary \acs{OFDM} modulation and demodulation, circular convolution is diagonalized by
the physical subcarrier gains
\begin{equation}
  h_k=\sum_{\ell=0}^{W-1}h[\ell]\,e^{-j2\pi k\ell/N}
  =\sqrt N[\mat F_N\vct h_N]_k,
  \qquad k\in\mathcal S,
  \label{eq:hf}
\end{equation}
where $\vct h_N$ is $\vct h_W$ zero-padded to length $N$.

The coefficients are
collected into $\vct h_f=[h_k]_{k\in\mathcal S}=\mat A_{\mathcal S}\vct h_W\in\C^{M}$,
where $\mat A_{\mathcal S}\in\C^{M\times W}$ is the partial \acs{DFT} matrix that
maps delay taps to observed subcarriers: its row $m\in\{0,\dots,M-1\}$ corresponds
to subcarrier $k=k_0+m$, its column $\ell\in\{0,\dots,W-1\}$ corresponds to delay
tap $\ell$, and
\begin{equation*}
  [\mat A_{\mathcal S}]_{m,\ell}=e^{-j2\pi(k_0+m)\ell/N}.
\end{equation*}
Equivalently, $\mat A_{\mathcal S}=\sqrt N[\mat F_N]_{\mathcal S,0:W-1}$ consists of
the rows of $\sqrt N\mat F_N$ indexed by $\mathcal S$ and its first $W$ columns, so
$\vct h_f$ is simply the $N$-point \acs{DFT} of the delay taps, evaluated on the
observed band. Its second-order description is the
observed frequency covariance
\begin{equation}
  \Rf\triangleq\E[\vct{h}_f\vct{h}_f^{H}]
  =\mat A_{\mathcal S}\,\Ch\,\mat A_{\mathcal S}^{H}\in\C^{M\times M},
  \label{eq:Rgeneral}
\end{equation}
with $\Ch\triangleq\E[\vct h_W\vct h_W^{H}]\in\C^{W\times W}$.

General rank statements use $\Ch$; the occupied-tap formula requires the
delay-uncorrelated special case
$\Ch=\Ph\triangleq\diag(p_u[0],\dots,p_u[W-1])$ with $p_u[\ell]=\E[|h[\ell]|^2]$
(Assumption~\ref{as:us}). Thus
$\E[|h_k|^2]=\sum_\ell p_u[\ell]$; under the unit-average-energy convention this
equals one, making $\gamma=E_s/N_0$ below the average received \acs{SNR} per allocated
subcarrier. Rank and normalized correlation are invariant to the \acs{DFT} scaling,
whereas covariance eigenvalues and determinant constants use the physical
normalization in \eqref{eq:hf}. Equations
\eqref{eq:cascade}--\eqref{eq:Rgeneral} contain no waveform- or
receiver-specific quantity.

\subsection{Assumptions}
The results below invoke different subsets of the following; we name the ones each
proof uses rather than assuming all globally.

\begin{assumption}[Branch normalization and uncorrelatedness]\label{as:norm}
Each branch has unit average energy and distinct branches are mutually
uncorrelated, as in \eqref{eq:branchnorm}, consistent with distinct repeater
geometries and independently scattered paths. This justifies both the
power-preserving $\alpha$ of \eqref{eq:alpha} and the additivity of branch powers
in the composite \acs{PDP}.
\end{assumption}

\begin{assumption}[\ac{US}]\label{as:us}
For results requiring a \acs{PDP} Fourier representation or the occupied-tap rank
formula, the effective taps are zero-mean and uncorrelated across delay,
$\E[h[\ell]h^*[\ell']]=p_u[\ell]\,\delta[\ell-\ell']$, $p_u[\ell]\ge0$,
where $\delta[k]$ denotes the discrete Kronecker delta, equal to one for $k=0$
and zero otherwise. Equivalently, $\Ch=\Ph$. This is the classical \acs{US} condition
\cite{Bello1963}; time stationarity is not required here.
\end{assumption}

\begin{remark}[A sufficient cascaded-channel condition for \acs{US}]\label{rem:cascadeus}
Assumption~\ref{as:us} is satisfied by the standard independent zero-mean
uncorrelated-tap model for the two hops. In particular, let
$u_r[m]=h_{\mathrm{UR},r}[m]$ and $v_r[q]=h_{\mathrm{RG},r}[q]$ be independent
zero-mean random vectors with
\begin{align}
 \E[u_r[m]u_r^*[m']]&=p_{\mathrm{UR},r}[m]\delta[m-m'],\\
 \E[v_r[q]v_r^*[q']]&=p_{\mathrm{RG},r}[q]\delta[q-q'].
\end{align}

For $h_{c,r}[\ell]=\sum_m u_r[m]v_r[\ell-m]$, independence of the two hops gives
\begin{align}
 \E[h_{c,r}[\ell]h_{c,r}^*[\ell']]
 &=\sum_{m,m'}\E[u_r[m]u_r^*[m']]
   \nonumber\\[-2pt]
 &\quad\times\E[v_r[\ell-m]v_r^*[\ell'-m']]\nonumber\\
 &=\delta[\ell-\ell']\sum_m
   p_{\mathrm{UR},r}[m]p_{\mathrm{RG},r}[\ell-m].
 \label{eq:cascadeus}
\end{align}

Moreover, $\E[h_{c,r}[\ell]]=0$ by the same independence and zero-mean
conditions. Thus the cascade taps are uncorrelated across delay, although they
are generally dependent and non-Gaussian. A deterministic processing-delay shift
preserves this property. Suppose the direct branch also has zero-mean taps that are uncorrelated
across delays and distinct branches are mutually uncorrelated as in
Assumption~\ref{as:norm}. With $p_i[\ell]\triangleq\E[|b_i[\ell]|^2]$, we obtain
\begin{equation}
 \E[h[\ell]h^*[\ell']]
 =\alpha^2\delta[\ell-\ell']\sum_{i=0}^{R}
   \beta_i^2p_i[\ell],
 \label{eq:compositeus}
\end{equation}
and hence satisfies Assumption~\ref{as:us}.

These are sufficient physical
conditions, not additional requirements for the algebraic results that assume
\acs{US} directly.
\end{remark}

\begin{assumption}[\acs{CP}-feasible \acs{OFDM} regime]\label{as:cp}
The complete direct-plus-repeater impulse response lies in
$\{0,\dots,L_{\mathrm{CP}}\}$, where $W=L_{\mathrm{CP}}+1\le M\le N$.
Every repeater branch obeys \eqref{eq:cpbranch}. Thus \acs{CP} removal yields circular
convolution and, when the operational benchmark is invoked, the scalar model
\eqref{eq:rxscalar}; channels beyond the \acs{CP} and their \acs{ISI}/\acs{ICI} are excluded.
\end{assumption}

\begin{table*}[t]
\caption{Principal notation. Other symbols are defined at first use.}
\label{tab:notation}
\centering
\footnotesize
\begin{tabular}{@{}p{0.10\textwidth}p{0.35\textwidth}p{0.10\textwidth}p{0.35\textwidth}@{}}
\toprule
\textbf{Symbol} & \textbf{Meaning} & \textbf{Symbol} & \textbf{Meaning} \\
\midrule
$N$ & \acs{OFDM} \acs{DFT} size & $M,\mathcal S$ & observed-subcarrier count and contiguous set \\
$L_{\mathrm{CP}},W$ & \acs{CP} length and tap window, $W=L_{\mathrm{CP}}+1$ & $T_s,\Delta f$ & sample period and physical frequency separation \\
$R,r$ & repeater count and repeater index & $\tau_r,w_r,g_r$ & processing delay, support width, and gain \\
\shortstack{$h_d,h_{\mathrm{UR},r},$\\$h_{\mathrm{RG},r}$} & direct and two repeater-hop responses & $h[\ell],h_k$ & composite delay tap and subcarrier coefficient \\
$p_u[\ell],p[\ell]$ & unnormalized and normalized \acs{PDP} samples & $\sigma_T,B_c$ & \acs{RMS} delay spread and coherence bandwidth \\
$\Rf$ & frequency-domain channel covariance & $\mathcal O,L_{\mathrm{occ}}$ & occupied delay taps and their number \\
$\mathcal D,\mathcal B_r$ & direct and repeater tap supports & $n,K_R,\lambda$ & fixed count, Poisson count, and its mean \\
$\pi_b,c_b,K$ & per-repeater tap coverage, covering starts, valid starts & $\gamma,d(\vct\delta)$ & \acs{SNR} and pairwise diversity order \\
$\vct\delta,\overline{\mat G}_{\vct\delta}$ & codeword difference and event weighting & $\kappa$ & \acs{PDP} power-shape efficiency \\
\bottomrule
\end{tabular}
\end{table*}

\section{\acs{PDP} Reshaping, \acs{RMS} Delay Spread, and Coherence Bandwidth}
\label{sec:thm1}

This section answers one question: how does the composite delay distribution set
the local behavior of the frequency correlation, and what does adding one branch
do to the delay variance? All statements here are local (near zero frequency
separation) or exact-identity; none asserts global monotonicity in the repeater
count.

\subsection{Classical \acs{PDP}--frequency-correlation Fourier pair}
Collect the (unnormalized) per-tap powers over the \acs{CP}-feasible window
$\ell\in\{0,\dots,W-1\}$ (Assumption~\ref{as:cp}) into the vector
$\pu\triangleq\big(p_u[0],\dots,p_u[W-1]\big)^{\!\top}\in\R_{\ge0}^{W}$, and
define the normalized \acs{PDP} vector by entrywise scaling,
\begin{equation}
 \begin{aligned}
  \Pi&\triangleq\sum_m p_u[m],\\
  \pdist&\triangleq\frac{\pu}{\Pi}\in\R_{\ge0}^{W},
  \qquad p[\ell]\triangleq\frac{p_u[\ell]}{\Pi}.
 \end{aligned}
  \label{eq:pnorm}
\end{equation}
so that $p[\ell]\ge0$ and $\sum_\ell p[\ell]=1$.

Under uncorrelated scattering,
the spaced-frequency correlation is the Fourier transform of the \acs{PDP}
\cite{Bello1963,ProakisSalehi,TseViswanath}:
\begin{equation}
  \begin{split}
  \rho_H(\Delta f)
  &=\sum_{\ell}p[\ell]e^{\,j2\pi\Delta f\,\ell T_s},\\
  \rho_H(\nu)\;&\triangleq\;
  \frac{\E[h_k h_{k+\Delta k}^{*}]}{\E[|h_k|^2]}
  =\sum_{\ell}p[\ell]\,e^{\,j2\pi\nu\ell}\\
  &=\varphi_{D}(\nu),\qquad
  \nu=\tfrac{\Delta k}{N}=\Delta fT_s,
  \end{split}
  \label{eq:cf}
\end{equation}
where $\varphi_D$ is the equivalent characteristic-function notation used only in
the proofs, with the \acs{PDP} regarded as the mass function of a delay-tap index $D$.

The continuous-delay form is
$\rho_H(\Delta f)=\int p(\tau)e^{j2\pi\Delta f\tau}\,d\tau$. Thus the \acs{PDP} shape, rather than its absolute power scale, sets correlation across subcarriers. Expanding the two \acs{DFT} coefficients and applying
Assumption~\ref{as:us} removes all unequal-delay cross terms; normalization by
the zero-separation value gives \eqref{eq:cf}.

\subsection{Composite \acs{PDP} as a power-weighted branch sum}
Let branch $i\in\{0,1,\dots,R\}$, where $i=0$ denotes the direct branch, have normalized per-branch
\acs{PDP} $\qdisti=\big(q_i[0],\dots,q_i[W-1]\big)^{\!\top}$, where $q_i[\ell]$
is the normalized power in delay bin $\ell$ and $\sum_\ell q_i[\ell]=1$, and
fractional power
\begin{equation}
  a_i=\frac{\beta_i^2}{\sum_{j}\beta_j^2}
  =\frac{\beta_i^2}{1+\sum_r g_r^2},
  \qquad \sum_i a_i=1,\; a_i\ge 0,
  \label{eq:weights}
\end{equation}
(using $\Pi_i=1$ from Assumption~\ref{as:norm} and $\beta_0=1$, $\beta_r=g_r$).

By the mutual branch uncorrelatedness of Assumption~\ref{as:norm} the branch
powers add, so the composite normalized \acs{PDP} is the mixture
\begin{equation}
  \pdist=\sum_{i=0}^{R}a_i\,\qdisti,
  \qquad\text{i.e.}\qquad p[\ell]=\sum_{i=0}^{R}a_i\,q_i[\ell].
  \label{eq:mixture}
\end{equation}

Thus the composite \acs{PDP} is simply the power-weighted sum of the direct and
repeater \acsp{PDP}. Write the centroid and variance of branch $i$ as
\begin{equation}
  \mu_i\triangleq\sum_\ell \ell q_i[\ell],\qquad
  \sigma_i^2\triangleq\sum_\ell(\ell-\mu_i)^2q_i[\ell].
  \label{eq:branchmoments}
\end{equation}

If the branch shape is a shift of a zero-referenced template, $q_i[\ell]=
\mathring q_i[\ell-\tau_i]$, then $\mu_i=\tau_i+\mathring\mu_i$ and
$\sigma_i^2=\mathring\sigma_i^2$: the offset $\tau_i$ enters the centroid
additively and leaves the per-branch variance unchanged.

\subsection{Statement and proof}

\begin{theorem}[Repeater delay separation and local correlation]\label{thm:1}
Suppose Assumptions~\ref{as:norm} and~\ref{as:cp} hold, so that the composite
\acs{PDP} is the power-additive mixture \eqref{eq:mixture} on the \acs{CP}-feasible
window, and
let the branch \acsp{PDP} $\qdisti$ have power fractions $a_i$, centroids $\mu_i$, and
variances $\sigma_i^2$. Parts~(iii) and~(iv) additionally require Assumption~\ref{as:us}.
\begin{enumerate}
\item[(i)] \textbf{(Composite \acs{RMS} delay spread.)} With
$\bar\mu=\sum_i a_i\mu_i$,
\begin{equation}
  \sigma_D^2
  =\underbrace{\sum_{i}a_i\,\sigma_i^2}_{\text{within-branch}}
  \;+\;\underbrace{\sum_{i}a_i\,(\mu_i-\bar\mu)^2}_{\text{branch-delay spread}}.
  \label{eq:lotv}
\end{equation}

The second term is zero exactly when the active branch centroids coincide.
Relative to an aligned baseline with the same branch shapes and weights, repeater delay
separation therefore adds the nonnegative branch-delay-spread term.
\item[(ii)] \textbf{(Exact incremental identity.)} If a current \acs{PDP}
$P$ with mean $\mu$ and variance $\sigma^2$ is replaced by the one-branch mixture
$(1-\varepsilon)P+\varepsilon Q$ with weight $0<\varepsilon<1$ (adding a branch of
gain $g_{\mathrm{new}}$ gives
$\varepsilon=g_{\mathrm{new}}^2/(1+\sum_{r=1}^{R}g_r^2+g_{\mathrm{new}}^2)$), where
$Q$ has mean $\mu_Q$ and variance $\sigma_Q^2$, then
\begin{equation}
  \Delta\sigma^2
  =\varepsilon(\sigma_Q^2-\sigma^2)+\varepsilon(1-\varepsilon)(\mu_Q-\mu)^2 .
  \label{eq:incvar}
\end{equation}

Hence for $\varepsilon>0$ the variance increases iff
$(1-\varepsilon)(\mu_Q-\mu)^2>\sigma^2-\sigma_Q^2$; a branch concentrated near the
current centroid ($\mu_Q\approx\mu$, $\sigma_Q^2<\sigma^2$) can decrease it.
\item[(iii)] \textbf{(\acs{RMS}-spread/coherence-bandwidth relation.)} Under
Assumption~\ref{as:us},
\begin{equation}
  |\rho_H(\nu)|^2 = 1-4\pi^2\,\sigma_{D}^2\,\nu^2+o(\nu^2),
  \qquad \nu\to0.
  \label{eq:curv}
\end{equation}

For $\sigma_D>0$ (nondegenerate \acs{PDP}) and $\theta<1$ sufficiently close to
one, the local threshold crossing
$B^{\mathrm{loc}}_{c,\nu}(\theta)=\inf\{\nu>0:|\rho_H(\nu)|\le\theta\}$ exists and
\begin{equation}
  B^{\mathrm{loc}}_{c,\nu}(\theta)=\frac{\sqrt{1-\theta^2}}{2\pi\sigma_D}\,[1+o(1)],
  \qquad \theta\uparrow1.
  \label{eq:bcloc}
\end{equation}

Equivalently, in hertz,
$B^{\mathrm{loc}}_{c}(\theta)=
\sqrt{1-\theta^2}/(2\pi\sigma_T)\,[1+o(1)]$, where
$\sigma_T=T_s\sigma_D$. This makes the standard
$B_c\sim1/\sigma_T$ coherence-bandwidth rule precise near unit correlation
\cite{ProakisSalehi,TseViswanath}.
\item[(iv)] \textbf{(Common-shape factorization.)} If every branch \acs{PDP} is a
shift of a common normalized shape $Q$, i.e., $q_i[\ell]=Q[\ell-\tau_i]$ for all
$i$ with no edge truncation, and
$\varphi_Q(\nu)\triangleq\sum_\ell Q[\ell]e^{\,j2\pi\nu\ell}$ denotes the
characteristic function of $Q$, then
\begin{equation}
  \rho_H(\nu)=\underbrace{\varphi_{Q}(\nu)}_{\text{shape}}
  \cdot\underbrace{\Big(\textstyle\sum_i a_i e^{\,j2\pi\nu\tau_i}\Big)}_{\Phi_\tau(\nu)},
  \label{eq:factor}
\end{equation}
so that $|\rho_H(\nu)|\le|\varphi_{Q}(\nu)|$.

The offset factor attains its bound,
$|\Phi_\tau(\nu)|=1$, iff $\nu(\tau_i-\tau_j)\in\mathbb Z$ for every pair
with $a_ia_j>0$ (a phase-alignment condition); the product bound
$|\rho_H(\nu)|=|\varphi_{Q}(\nu)|$ holds whenever either that phase
alignment holds or $\varphi_{Q}(\nu)=0$ (both sides vanish). For integer
offsets the phase-alignment set is nonempty at nonzero frequencies, so the
contraction is not strict off the origin.
\end{enumerate}
\end{theorem}

\begin{proof}
(i) For compact bookkeeping in the proof only, introduce a branch index
$J$ with $\Pr(J=i)=a_i$ and conditional delay-tap \ac{PMF} $q_i$. Apply the law of total variance
$\Var(D)=\E[\Var(D\mid J)]+\Var(\E[D\mid J])$ with the branch label $J$; boundedness
(Assumption~\ref{as:cp}) guarantees the moments. Over $\Pr(J=i)=a_i$ the
conditional variance has mean $\sum_i a_i\sigma_i^2$ and the conditional mean has
mean $\sum_i a_i\mu_i=\bar\mu$ (tower property) and variance
$\sum_i a_i(\mu_i-\bar\mu)^2\ge0$, which is \eqref{eq:lotv}. The between-branch
term, a sum of nonnegatives, vanishes iff $\mu_i=\bar\mu$ for every $a_i>0$.
Against a centroid-aligned baseline the within-branch term is unchanged, so the
between-branch term is the entire difference.

(ii) With $P_\varepsilon=(1-\varepsilon)P+\varepsilon Q$, the mixture mean
is $\bar\mu_\varepsilon=(1-\varepsilon)\mu+\varepsilon\mu_Q$ and, by (i) applied to
the two-component mixture,
$\Var(P_\varepsilon)=(1-\varepsilon)\sigma^2+\varepsilon\sigma_Q^2
+(1-\varepsilon)(\mu-\bar\mu_\varepsilon)^2+\varepsilon(\mu_Q-\bar\mu_\varepsilon)^2$.
Using $\mu-\bar\mu_\varepsilon=\varepsilon(\mu-\mu_Q)$ and
$\mu_Q-\bar\mu_\varepsilon=(1-\varepsilon)(\mu_Q-\mu)$, the last two terms collapse
to $\varepsilon(1-\varepsilon)(\mu_Q-\mu)^2$, giving
$\Var(P_\varepsilon)=\sigma^2+\varepsilon(\sigma_Q^2-\sigma^2)
+\varepsilon(1-\varepsilon)(\mu_Q-\mu)^2$, i.e.\ \eqref{eq:incvar}; the sign
condition is immediate.

(iii) By the classical Fourier-pair identity \eqref{eq:cf},
$\rho_H(\nu)=\varphi_D(\nu)=\E[e^{\,j2\pi\nu D}]$. A second-order expansion
(valid since $D$ has finite support) gives
$\varphi_D(\nu)=1+j2\pi\nu\bar\mu-\tfrac12(2\pi\nu)^2\E[D^2]+o(\nu^2)$, so
$|\varphi_D|^2=1-(2\pi\nu)^2(\E[D^2]-\bar\mu^2)+o(\nu^2)
=1-4\pi^2\sigma_D^2\nu^2+o(\nu^2)$, which is \eqref{eq:curv}. For $\sigma_D>0$ the
quadratic term is strictly negative, so $|\rho_H(\nu)|<1$ for small $\nu>0$ and
$|\rho_H(0)|=1$; continuity yields a crossing of any level $\theta<1$ close enough
to one, and solving $1-(2\pi\sigma_D\nu)^2=\theta^2$ to leading order gives
\eqref{eq:bcloc}. (For a single-bin \acs{PDP}, $\sigma_D=0$ and $|\rho_H|\equiv1$, so the
crossing does not exist; the nondegeneracy hypothesis excludes this.)

(iv) The common-shape hypothesis gives the Fourier-shift relation
$\varphi_{q_i}(\nu)=\varphi_Q(\nu)\,e^{\,j2\pi\nu\tau_i}$, so by linearity over
\eqref{eq:mixture}
\begin{equation*}
  \varphi_D(\nu)=\varphi_Q(\nu)\sum_i a_i e^{\,j2\pi\nu\tau_i},
\end{equation*}
which is \eqref{eq:factor}.

Here $\Phi_\tau(\nu)$ is a normalized sum of unit
phasors, so $|\Phi_\tau(\nu)|\le1$ with equality iff
$e^{\,j2\pi\nu\tau_J}$ is almost surely constant, i.e.\ iff
$\nu(\tau_i-\tau_j)\in\mathbb Z$ for every $a_ia_j>0$. Hence
$|\rho_H|=|\varphi_Q|\,|\Phi_\tau|\le|\varphi_Q|$. The product bound is attained
either in this phase-alignment case or when $\varphi_Q(\nu)=0$, since then both
sides vanish irrespective of $\Phi_\tau$; for instance a shape uniform on
$\{0,1\}$ with offsets $0,1$ has $\varphi_Q(1/2)=0$, so equality holds at
$\nu=\tfrac12\notin\mathbb Z$. For integer offsets the phase-alignment set is
nonempty at nonzero $\nu$, so the contraction is not strict away from the origin.
\end{proof}

\begin{figure}[t]
\centering
\includegraphics[width=\columnwidth]{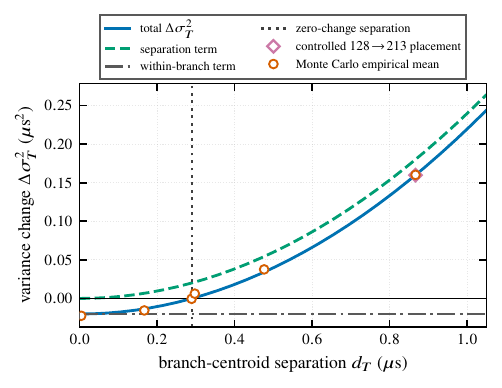}
\caption{Exact decomposition of the variance increment in
\eqref{eq:incvar}. The added branch initially reduces spread because it is
narrower than the current \acs{PDP}; beyond the analytical zero crossing, centroid
separation dominates. The diamond marks the controlled $L=128\to213$ outward
placement. Open circles are Monte Carlo delay-sampling estimates using $10^3$
samples per placement; only their empirical means are shown. Their scatter
about the exact sum in \eqref{eq:incvar} makes the finite-sample behavior
visible. The three displayed components satisfy
\eqref{eq:incvar} pointwise in physical delay units.}
\label{fig:thm1-incremental-variance}
\end{figure}

\begin{figure}[t]
\centering
\includegraphics[width=\columnwidth]{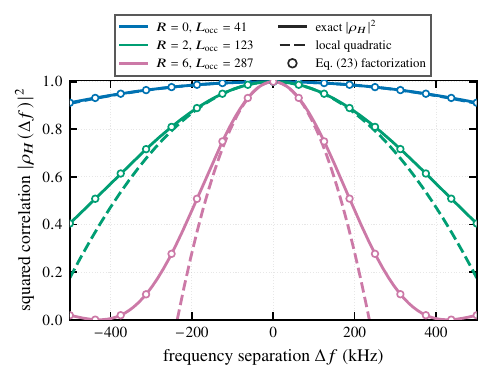}
\caption{Exact squared frequency correlation (solid), local quadratic (dashed),
and independent evaluations of the exact factorization in \eqref{eq:factor}
(open circles) for $R=0,2,6$. The common 41-bin rectangular branch shape and
adjacent shifts give $L_{\rm occ}=41,123,287$; the factorization markers from
\eqref{eq:factor} overlap the
finite-sum numerical correlations to floating-point precision.
For this controlled adjacent outward-support construction, increasing $R$
increases the \acs{RMS} delay spread and steepens the near-origin correlation
curvature. The exact flat-\acs{PDP} curves exhibit their Dirichlet-kernel main-lobe and
null behavior, whereas each dashed approximation ends at zero because its
negative continuation is nonphysical; the growing discrepancy shows the local
scope of \eqref{eq:curv}.}
\label{fig:thm1-local-bandwidth}
\end{figure}

To translate the preceding identities into wireless-design intuition,
Figs.~\ref{fig:thm1-incremental-variance} and
\ref{fig:thm1-local-bandwidth} visualize two complementary consequences of
Theorem~\ref{thm:1}.  The first isolates part~(ii), showing when the centroid
separation of an added branch overcomes the within-branch variance mismatch and
makes the composite delay spread increase rather than decrease.  The second
connects parts~(iii)--(iv), showing how the resulting delay spread steepens the
near-origin frequency-correlation curvature and narrows the local coherence
bandwidth, while independently verifying the common-shape factorization.

To place both effects on a practical frequency grid, the figures use a common
industrial \acs{NR} \ac{FR1} waveform baseline:
100-MHz channel bandwidth,
30-kHz \ac{SCS}, 273 resource blocks ($M=3276$ occupied subcarriers), a 4096-point
implementation \acs{DFT}, and the shortest 288-sample normal \acs{CP}.  These bandwidth,
resource-grid, and \acs{CP} choices follow \acs{GPP} TS~38.104 and TS~38.211~\cite{3GPP38104,3GPP38211,RohdeSchwarzNRParameters}.  Thus
$T_s=8.138$~ns and the conservative \acs{CP}-feasible window is $W=289$ bins. The
theorem-specific \acsp{PDP} are synthetic rather than standardized channel profiles.

Figure~\ref{fig:thm1-incremental-variance} applies \eqref{eq:incvar} to the
controlled flat-support transition $L=128\to213$.  The current flat \acs{PDP} has
$\sigma_T=300.69$~ns, the added 85-bin rectangular branch has
$\sigma_{Q,T}=199.67$~ns, and $\varepsilon=85/213$.  The negative within-branch
term is overcome at the exact critical centroid separation $d_T=290.03$~ns.
The controlled outward placement has $d_T=866.70$~ns and yields
$\Delta\sigma_T^2=0.15997~\mu\mathrm{s}^2$. Thus the construction increases
spread, while the negative region visibly preserves the theorem's warning that
an arbitrary added branch can reduce it. Open circles independently estimate
the increment from $10^3$ \ac{IID} samples of the delay-mixture variable at each of
six \acs{CP}-feasible integer starts. Only the empirical means are
displayed. In particular, starts 57 and 58 bracket the analytical
zero crossing, whereas start 128 is the controlled outward empty-bin
construction. This is a statistical check of the \acs{PDP}-mixture identity, not a
physical fading or channel-estimation simulation.

Figure~\ref{fig:thm1-local-bandwidth} compares the exact finite-sum correlation
with \eqref{eq:curv} for $R=0,2,6$. For this illustration, the direct and
repeater branches all have the same 41-bin rectangular shape, equal weights,
and adjacent shifts. The displayed flat occupied supports therefore have
lengths $41,123,287$, leaving two \acs{CP}-feasible bins unused at $R=6$. Their \acs{RMS}
delay spreads are $96.29$, $288.95$, and $674.23$~ns, respectively.
For every $R$, the exact and quadratic curves agree in value and curvature at the origin.
The progressively steeper curvature shows directly that outward support filling
narrows the local coherence bandwidth. It also makes the approximation depart
from the exact correlation at a smaller absolute $|\Delta f|$ as $R$ grows,
which emphasizes that \eqref{eq:curv} is local. For any selected
$\theta\uparrow1$, solving the quadratic gives
$\widehat B_c^{\rm loc}=\sqrt{1-\theta^2}/(2\pi\sigma_T)$, and its convergence
to the exact crossing is precisely the $[1+o(1)]$ statement in
\eqref{eq:bcloc}; finite-threshold equality is not claimed. Each dashed curve
is therefore displayed only until it reaches zero: its formal negative
continuation cannot represent a squared correlation and lies outside the local
regime. The open circles evaluate \eqref{eq:factor} independently as the
product of the 41-bin rectangular-shape transform and the equal-weight offset
phasor sum. Their pointwise overlap with the finite-\acs{PDP} Fourier sums confirms
the exact common-shape factorization rather than another approximation.

\begin{remark}[Rectangular-shape example]
As a single illustration of \eqref{eq:factor} (not a general ordering), a
rectangular shape $Q$ of width $w$ bins has
$\varphi_Q(\nu)=e^{\,j\pi\nu(w-1)}\,\dfrac{\sin(\pi\nu w)}{w\sin(\pi\nu)}$
(a Dirichlet kernel), and the offset factor $\Phi_\tau$ modulates it as in
\eqref{eq:factor}. We do not use this example to claim a coherence-bandwidth
ordering; the local curvature \eqref{eq:curv} is the only ordering asserted.
\end{remark}

\section{Frequency-Covariance Rank and \acs{CP}-Window Saturation}
\label{sec:thm2}

Theorem~\ref{thm:1} describes local correlation. We now give the exact rank of
the frequency covariance, i.e., an algebraic, waveform-independent quantity, and, separately, the Gaussian-benchmark condition under which that rank is
attained as an error-probability diversity order. The two are deliberately kept
apart: the rank is a channel property, whereas operational diversity depends on
the fading law, the code, and the error event. The engineering headline is that,
under \acs{US}, each newly occupied delay tap adds one available frequency-diversity
mode until the \acs{CP} window is full.

\subsection{Principal results}

\begin{theorem}[Occupied delay taps determine frequency-covariance rank]\label{thm:2}
Let $\Rf=\mat A_{\mathcal S}\Ch\mat A_{\mathcal S}^{H}$ as in
\eqref{eq:Rgeneral}. Then:
\begin{enumerate}
\item[(i)] \textbf{(General bound.)} $\rank(\Rf)\le\min\{M,\rank(\Ch)\}$.
\item[(ii)] \textbf{(Occupied-tap rank.)} Under Assumption~\ref{as:us}
($\Ch=\Ph$), with $\mathcal O=\{\ell:p_u[\ell]>0\}$, $L_{\mathrm{occ}}=|\mathcal O|$,
and contiguous $\mathcal S=\{k_0,\dots,k_0+M-1\}$,
\begin{equation}
  \ \rank(\Rf)=\min\!\big(M,\,L_{\mathrm{occ}}\big).\
  \label{eq:rank}
\end{equation}

In the \acs{CP}-feasible operating regime of Assumption~\ref{as:cp},
$L_{\mathrm{occ}}\le W\le M$, so \eqref{eq:rank} reduces to
\begin{equation}
  \rank(\Rf)=L_{\mathrm{occ}}.
  \label{eq:rankscoped}
\end{equation}
\item[(iii)] \textbf{(Support monotonicity.)} Under the part-(ii) hypotheses, and
for a mutually uncorrelated added branch that leaves existing tap powers positive,
if a new branch changes the support from $\mathcal O_R$ to
$\mathcal O_{R+1}=\mathcal O_R\cup\mathcal B_{R+1}$, where
$\mathcal B_{R+1}=\operatorname{supp}(b_{R+1})$ is the tap support of the added
branch as defined after \eqref{eq:cpbranch}, then $\rank(\Rf)$ is
nondecreasing, and increases strictly iff
\begin{equation}
  \mathcal B_{R+1}\setminus\mathcal O_R\ne\varnothing
  \quad\text{and}\quad |\mathcal O_R|<W,
  \label{eq:strictrank}
\end{equation}
with positive power in every newly added bin. Under
Assumption~\ref{as:cp}, $\mathcal B_{R+1}\subseteq\{0,\dots,W-1\}$, so the first
condition already implies the second; the second is displayed to make the
saturation mechanism explicit.

Distinct starts alone are
neither necessary nor sufficient; the set condition \eqref{eq:strictrank} is what
matters.
\item[(iv)] \textbf{(\acs{CP}-window saturation.)} If part~(ii) applies and Assumption~\ref{as:cp} holds,
$L_{\mathrm{occ}}\le W\le M$ and hence $\rank(\Rf)=L_{\mathrm{occ}}\le W$.
The rank reaches its saturation limit $W$ exactly at full occupancy of the
\acs{CP}-feasible window.
\end{enumerate}
\end{theorem}

\begin{proof}
(i) $\rank(\mat A_{\mathcal S}\Ch\mat A_{\mathcal S}^H)\le\min\{\rank(\mat
A_{\mathcal S}),\rank(\Ch)\}\le\min\{M,\rank(\Ch)\}$.
(ii) With $\Ch=\Ph\succeq0$,
$\rank(\Rf)=\rank(\mat A_{\mathcal S}\Ph^{1/2})=\rank(\mat A_{\mathrm{occ}})$,
where $\mat A_{\mathrm{occ}}\in\C^{M\times L_{\mathrm{occ}}}$ keeps the columns for
occupied bins (zero columns of $\Ph^{1/2}$ drop out). The column for bin $\ell$ is
$\vct a_\ell=e^{-j2\pi k_0\ell/N}[\omega_\ell^{m}]_{m=0}^{M-1}$ with
$\omega_\ell=e^{-j2\pi\ell/N}$, so $\mat A_{\mathrm{occ}}=\mat V\diag(e^{-j2\pi k_0\ell/N})$
with $\mat V$ Vandermonde. The occupied indices $\ell\in\{0,\dots,W-1\}\subseteq
\{0,\dots,N-1\}$ ($W\le N$) are distinct modulo $N$, so the nodes $\omega_\ell$ are
distinct; a distinct-node Vandermonde has rank $\min(M,L_{\mathrm{occ}})$ and the
diagonal factor is nonsingular, giving \eqref{eq:rank}. Arbitrarily small positive powers
affect conditioning but not the algebraic rank.
(iii) Under the hypotheses of part~(ii), and assuming the added branch is
mutually uncorrelated so existing positive tap powers remain positive,
$L_{\mathrm{occ}}=|\mathcal O|$ is a union cardinality, nondecreasing under adding
a branch; by \eqref{eq:rank} the rank rises iff a genuinely new tap is added
($\mathcal B_{R+1}\setminus\mathcal O_R\ne\varnothing$) before \acs{CP}-window saturation
($|\mathcal O_R|<W\le M$).
(iv) Assumption~\ref{as:cp} confines $\mathcal O$ to
$\{0,\dots,L_{\mathrm{CP}}\}$ and imposes $W\le M$, so part~(ii) gives
$\rank(\Rf)=L_{\mathrm{occ}}\le W$.
\end{proof}

We assume a contiguous allocation throughout. For noncontiguous subcarriers, distinct row and column indices alone do not guarantee full column rank.

\begin{corollary}[Support and power shape]\label{cor:flat}
\leavevmode\par
\raggedright
\begin{enumerate}
\item[(i)] \textbf{(Support-rank ceiling.)} Under Assumptions~\ref{as:us}
and~\ref{as:cp}, among \acsp{PDP} supported in the
\acs{CP}-feasible window, the maximum rank $W$ is reached exactly when
$L_{\mathrm{occ}}=W$, so this maximum depends only on the occupied
support and not on how power is distributed over it.
\item[(ii)] \textbf{(Fixed-support power-shape optimum.)}
On a fixed support of $r=L_{\mathrm{occ}}\le W\le M$ bins with fixed total power
$\Pi=\sum_{\ell}p_u[\ell]$, and for a fixed \ac{QAM} event satisfying
$\rank(\overline{\mat G}_{\vct\delta}^{1/2}\mat A_{\mathcal O})=r$, the
event-weighted product of nonzero eigenvalues is maximized iff the profile
is equal-power on that
support.
\end{enumerate}
No claim is made that flat power maximizes delay variance, nor that it is a
universal, code-independent coding-gain optimum.
\end{corollary}

\begin{figure}[t]
\centering
\includegraphics[width=\columnwidth]{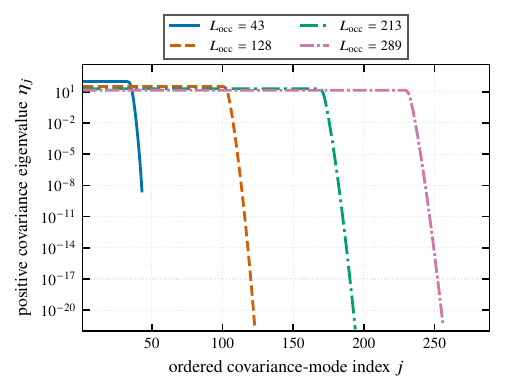}
\caption{Numerically resolved frequency-covariance spectra for nested \acs{CP}-feasible supports on
the \acs{NR} \acs{FR1} grid, computed as $\eta_j(\Rf)=\sigma_j^2(\mat X)$. Support sets rank;
the plateau--cliff shape shows partial-\acs{DFT} conditioning, while fixed trace spreads
energy over more modes as support grows. Modes below the numerical $10^{-22}$
display floor are omitted only from the visualization; the analytical rank
remains $L_{\rm occ}$.}
\label{fig:thm2-covariance-modes}
\end{figure}

To visualize Theorem~\ref{thm:2}(ii)--(iv),
Fig.~\ref{fig:thm2-covariance-modes} shows how newly occupied delay taps extend
the covariance spectrum toward the \acs{CP}-window ceiling, separating
support-determined mode count from eigenvalue strength at finite \acs{SNR}.

For this purpose, the figure uses equal-power profiles on the same nested
supports of sizes $43,128,213,289$ with $N=4096$, $M=3276$, and $W=289$.
Unit-power normalization gives $\tr(\Rf)=M$. Because
$\Rf=\mat X\mat X^H$ for
$\mat X=\mat A_{\mathcal O}\mat P_{\mathcal O}^{1/2}$, Fig.~\ref{fig:thm2-covariance-modes}
plots $\eta_j(\Rf)=\sigma_j^2(\mat X)$, computed from the thin matrix $\mat X$.
Theorem~\ref{thm:2} fixes their count at $L_{\rm occ}$. The knee near
$(M/N)L_{\rm occ}$ reflects observation of $M/N\simeq0.80$ of the \acs{DFT} grid, not
rank loss. Increasing support shares the fixed trace among more modes, extending
but lowering the plateau; weak tail modes may therefore be unusable at finite
\acs{SNR}. The $10^{-22}$ display floor removes roundoff-dominated values from the
visualization only; the analytical algebraic rank remains $L_{\rm occ}$.

The supporting results below establish, respectively, the operational
error-event rank condition and the fixed-support eigenvalue-product factorization.
The proof of Corollary~\ref{cor:flat} follows those lemmas.

\subsection{Gaussian rank--determinant benchmark}

For the operational error analysis, let $s_k$ denote the normalized symbol on
subcarrier $k$. The received frequency-domain samples are
\begin{equation}
  y_k=\sqrt{E_s}\,h_k s_k+n_k,\qquad k\in\mathcal S,
  \quad \E[|s_k|^2]=1,
  \label{eq:rxscalar}
\end{equation}
where $\mathcal S$ is the contiguous set of $M$ allocated subcarriers and
$n_k\overset{\mathrm{i.i.d.}}{\sim}\CN(0,N_0)$.

With entries ordered by
$k\in\mathcal S$, the equivalent vector model is
\begin{equation}
 \begin{aligned}
  \vct y&=\sqrt{E_s}\,\diag(\vct h_f)\vct s+\vct n,\\
  \vct n&\sim\CN(\vct0,N_0\mat I_M),\qquad
  \gamma\triangleq\frac{E_s}{N_0}.
 \end{aligned}
  \label{eq:rxvector}
\end{equation}

For two normalized frequency-domain codewords $\vct s$ and $\vct s'$, set
\begin{equation}
 \begin{aligned}
  \vct\delta&\triangleq\vct s-\vct s',\\
  \overline{\mat G}_{\vct\delta}
  &\triangleq\diag\big(|\delta_k|^2:k\in\mathcal S\big),\\
  \mat G_{\vct\delta}\triangleq
  \gamma\,\overline{\mat G}_{\vct\delta}.
 \end{aligned}
  \label{eq:Gdelta}
\end{equation}

The conditional squared Euclidean distance in noise units is therefore
\begin{equation}
  \frac{E_s}{N_0}\big\|\diag(\vct h_f)\vct\delta\big\|^2
  =\vct h_f^H\mat G_{\vct\delta}\vct h_f.
  \label{eq:distance}
\end{equation}

Both event matrices are diagonal and positive semidefinite. For $\gamma>0$,
they are positive definite exactly for a full-tone event, i.e., when
$\delta_k\ne0$ on every allocated subcarrier, and singular otherwise.
White \acs{IID} noise makes the frequency-domain noise covariance proportional to
identity, so no whitening is required; it does not make either event matrix
proportional to identity. In particular, general \acs{QAM} error events have unequal
nonzero weights and can also have zeros. Strictly positive diagonal weighting
preserves covariance rank, whereas zero diagonal entries can reduce the rank
experienced by that event. Lemma~\ref{lem:eig} below makes this precise.

To make the operational statement precise, suppose $\vct s$ is transmitted and
the receiver knows $\vct h_f$. Under coherent \ac{ML} detection,
the directed pairwise error event $\mathcal E(\vct s\!\to\!\vct s'\mid\vct h_f)$
is the event that the competing codeword $\vct s'$ has no larger Euclidean metric
than the transmitted codeword:
\begin{equation}
 \begin{split}
 \mathcal E(\vct s\!\to\!\vct s'\mid\vct h_f)
 \triangleq\big\{&\|\vct y-\sqrt{E_s}\diag(\vct h_f)\vct s'\|^2\\[-2pt]
 &\le \|\vct y-\sqrt{E_s}\diag(\vct h_f)\vct s\|^2\big\}.
 \end{split}
 \label{eq:pairevent}
\end{equation}

This is a binary metric-comparison event; in a larger codebook it need not mean
that the final detector output is $\vct s'$. Under the operational assumptions
below, distinct codewords produce distinct received hypotheses almost surely,
and continuous noise makes a metric tie a probability-zero event. Its
conditional \ac{PEP} is
\begin{equation}
 \Pr\!\big[\mathcal E(\vct s\!\to\!\vct s'\mid\vct h_f)\mid\vct h_f\big]
 =Q\!\left(\sqrt{\frac{\vct h_f^H\mat G_{\vct\delta}\vct h_f}{2}}\right),
 \label{eq:condpep}
\end{equation}
where $Q(x)\triangleq(2\pi)^{-1/2}\int_x^\infty e^{-t^2/2}\,dt$ is the standard
Gaussian tail function.

The average \acs{PEP} is
$P_{\mathrm{PEP}}(\vct\delta;\gamma)\triangleq
\E_{\vct h_f}\Pr[\mathcal E(\vct s\to\vct s'\mid\vct h_f)\mid\vct h_f]$.

\begin{assumption}[Gaussian benchmark]\label{as:ray}
For operational-diversity results only, $\vct h_f\sim\CN(\vct0,\Rf)$. This is an
equivalent Gaussian model; it is not the exact physical
cascaded-Rayleigh channel (Section~\ref{sec:dr}).
\end{assumption}

\begin{assumption}[Error-metric/noise condition]\label{as:noise}
For pairwise-error results, the received samples obey \eqref{eq:rxvector}; the
noise is white, independent of $\vct h_f$, and the conditional metric is
\eqref{eq:distance}. Hence its event-dependent diagonal weight is precisely
\eqref{eq:Gdelta}, with no equal-weight assumption.
\end{assumption}

\begin{assumption}[Nondegenerate allocated subcarriers]\label{as:tonevar}
For operational-diversity results, every allocated subcarrier has positive
channel variance,
$[\Rf]_{kk}=\E[|h_k|^2]>0$ for all $k\in\mathcal S$. This excludes deterministic
frequency nulls while allowing $\Rf$ to be singular through correlation across
subcarriers.
\end{assumption}

\subsubsection{Gaussian attainability (operational diversity)}
We apply the standard \acs{PEP} rank--determinant argument
\cite{Tarokh1998,TseViswanath} to the frequency-domain covariance.

\begin{lemma}[Gaussian quadratic-form exponent]\label{lem:eig}
Let $\vct h_f\sim\CN(\vct0,\Rf)$ (Assumption~\ref{as:ray}), suppose every
allocated subcarrier has positive variance (Assumption~\ref{as:tonevar}), and consider the
directed pairwise event \eqref{eq:pairevent} for $\vct s\ne\vct s'$, with
$\vct\delta=\vct s-\vct s'$ and conditional \acs{PEP} \eqref{eq:condpep}. Write
$\mat G_{\vct\delta}=\gamma\overline{\mat G}_{\vct\delta}$ as in
\eqref{eq:Gdelta}. Under the equivalent jointly Gaussian benchmark, represent
\begin{equation}
  \vct h_f=\Rf^{1/2}\vct z,\qquad
  \vct z\sim\CN(\vct0,\mat I_M),
  \label{eq:gaussianaux}
\end{equation}
and define the \acs{SNR}-free
quadratic-form matrix
\begin{equation}
  \overline{\mat B}_{\vct\delta}
  \triangleq\Rf^{1/2}\overline{\mat G}_{\vct\delta}\Rf^{1/2}.
  \label{eq:Bbar}
\end{equation}
Then the pairwise diversity order is
\begin{equation}
 \begin{aligned}
  d(\vct\delta)
  &\triangleq-\lim_{\gamma\to\infty}
  \frac{\log P_{\mathrm{PEP}}(\vct\delta;\gamma)}{\log\gamma}\\
  &=\rank\!\big(\overline{\mat G}_{\vct\delta}^{1/2}\Rf
  \overline{\mat G}_{\vct\delta}^{1/2}\big)
  \le\rank(\Rf).
 \end{aligned}
  \label{eq:dcode}
\end{equation}

The \acs{SNR}-free matrix in \eqref{eq:dcode} avoids counting $\gamma$ both in the
matrix eigenvalues and again in the high-\acs{SNR} limit.
For a fixed codeword pair, $d(\vct\delta)\in\{1,\ldots,\rank(\Rf)\}$ is
determined by $\vct\delta$ and $\Rf$, not by the realization of $\vct h_f$.
If every $\delta_k\ne0$, then $\overline{\mat G}_{\vct\delta}\succ0$ and
$d(\vct\delta)=\rank(\Rf)$; positive diagonal congruence preserves rank. If
some $\delta_k=0$, then both event matrices are singular and the event can
experience a smaller rank. For a finite codebook $\mathcal C$ with positive
\acs{SNR}-independent priors under \acs{ML} detection, the code diversity is
$d_{\mathcal C}=\min_{\vct x\ne\vct x'}d(\vct x-\vct x')$, with
$1\le d_{\mathcal C}\le\rank(\Rf)$ and
equality in the upper bound iff every nonzero difference event is full-rank on
$\operatorname{range}(\Rf)$. Thus achieving full diversity
$d_{\mathcal C}=\rank(\Rf)$ requires
every relevant error event to excite enough frequency modes.
\end{lemma}

\begin{proof}
Substituting \eqref{eq:gaussianaux} into \eqref{eq:distance} gives
\begin{equation}
  \vct h_f^H\mat G_{\vct\delta}\vct h_f
  =\gamma\,\vct z^H\overline{\mat B}_{\vct\delta}\vct z.
\end{equation}

Let $\eta_1,\dots,\eta_d$ be the positive eigenvalues of
$\overline{\mat B}_{\vct\delta}$, where
$d=\rank(\overline{\mat B}_{\vct\delta})$. A unitary diagonalization preserves
the $\CN(\vct0,\mat I_M)$ law of the coordinates, and the squared magnitudes of
the resulting independent scalar coordinates are unit-mean exponential random
variables. Therefore, for $s\ge0$,
\begin{equation}
 \E\!\left[e^{-s\gamma\vct z^H
 \overline{\mat B}_{\vct\delta}\vct z}\right]
 =\prod_{i=1}^{d}(1+s\gamma\eta_i)^{-1}.
 \label{eq:qfmgf}
\end{equation}

The nonzero eigenvalues of $\overline{\mat B}_{\vct\delta}$ equal those of
$\overline{\mat G}_{\vct\delta}^{1/2}\Rf
\overline{\mat G}_{\vct\delta}^{1/2}$, so their count is the rank in
\eqref{eq:dcode}. Because
$\vct s\ne\vct s'$ and $[\Rf]_{kk}>0$ on every allocated subcarrier,
\begin{equation}
 \operatorname{tr}(\overline{\mat G}_{\vct\delta}^{1/2}\Rf
 \overline{\mat G}_{\vct\delta}^{1/2})
 =\sum_{k\in\mathcal S}|\delta_k|^2[\Rf]_{kk}>0,
\end{equation}
so this positive-semidefinite matrix is nonzero and $d(\vct\delta)\ge1$.

Craig's identity applied to \eqref{eq:condpep} and \eqref{eq:qfmgf} gives
\begin{equation}
 P_{\mathrm{PEP}}(\vct\delta;\gamma)
 =\frac1\pi\int_0^{\pi/2}
 \prod_{i=1}^{d}\left(1+\frac{\gamma\eta_i}
 {4\sin^2\theta}\right)^{-1}d\theta.
 \label{eq:pepgaussian}
\end{equation}

Consequently,
\begin{equation}
 \lim_{\gamma\to\infty}\gamma^dP_{\mathrm{PEP}}
 =\frac{4^d}{\pi\prod_{i=1}^d\eta_i}
   \int_0^{\pi/2}\sin^{2d}\theta\,d\theta\in(0,\infty),
\end{equation}
so $P_{\mathrm{PEP}}(\vct\delta;\gamma)\doteq\gamma^{-d}$. The limit follows
by monotone convergence since each factor in the integrand
$\gamma(1+\gamma\eta_i/(4\sin^2\theta))^{-1}$ increases to
$4\sin^2\theta/\eta_i$ as $\gamma\to\infty$.

A finite union bound and a pairwise lower
bound preserve the smallest pairwise exponent over $\mathcal C$
\cite[Ch.~3]{TseViswanath}.
\end{proof}

\begin{remark}[No free full-diversity guarantee]
An ordinary \acs{DFT} spread or an interleaver alone does not guarantee
$|\delta_k|>0$ for every error event (e.g.\ the \acs{DFT} of a constant-difference
vector has a single nonzero coordinate). Nonzero difference on every subcarrier is a
simple sufficient condition for attaining $\rank(\Rf)$, but it is not necessary
when $\Rf$ is rank deficient. The exact condition is the event-wise rank equality
in \eqref{eq:dcode}; it must be verified for the code and covariance together.
\end{remark}

\subsubsection{Fixed-support coding-gain factorization}
After the factor $\gamma^{d(\vct\delta)}$ is extracted, the event-specific
Gaussian coding constant is governed by the nonzero eigenvalues of
$\overline{\mat G}_{\vct\delta}^{1/2}\Rf
\overline{\mat G}_{\vct\delta}^{1/2}$. When its rank $r$ is below $M$, this
$M\times M$ matrix has zero ordinary determinant, so the product of its $r$
nonzero eigenvalues takes the role of the determinant. In the standard
rank--determinant criterion, rank controls the high-\acs{SNR} slope and the product of
the nonzero eigenvalues controls the coding offset~\cite{Tarokh1998}, i.e., the
horizontal \acs{SNR} shift of the error-probability curve at a fixed slope, also
called the coding gain. The
following identity separates allocation/event geometry from \acs{PDP} shape on fixed
support.

\begin{lemma}[Fixed-support coding-gain factorization]\label{lem:prod}
Under the scoped regime, fix a support $\mathcal O$ of size
$r=L_{\mathrm{occ}}\le W\le M$. Let $\mat A_{\mathcal O}\in\C^{M\times r}$
collect its \acs{DFT} columns; it is tall (square only at the boundary $r=M$) and full
column rank. Let
$\mat P_{\mathcal O}=\diag(p_u[\ell])_{\ell\in\mathcal O}$, and fix a diagonal
\acs{QAM} event satisfying the exact rank condition
\begin{equation}
  \rank\!\big(\overline{\mat G}_{\vct\delta}^{1/2}
  \mat A_{\mathcal O}\big)=r.
  \label{eq:prodrankcondition}
\end{equation}
Then
\begin{equation}
 \begin{aligned}
  &\prod_{j=1}^{r}\lambda_j^{+}\!\left(
  \overline{\mat G}_{\vct\delta}^{1/2}\mat A_{\mathcal O}
  \mat P_{\mathcal O}\mat A_{\mathcal O}^{H}
  \overline{\mat G}_{\vct\delta}^{1/2}\right)\\
  &\quad=\underbrace{\det\!\big(\mat A_{\mathcal O}^{H}
  \overline{\mat G}_{\vct\delta}\mat A_{\mathcal O}\big)}
  _{\text{allocation/event geometry}}
  \;\underbrace{\prod_{\ell\in\mathcal O}p_u[\ell]}_{\text{shape}},
 \end{aligned}
  \label{eq:prodfac}
\end{equation}
where $\lambda_j^{+}(\cdot)$ denotes the $j$th positive eigenvalue.

If instead $\mat G_{\vct\delta}=\gamma\overline{\mat G}_{\vct\delta}$ is used
inside the congruence, both sides acquire the single factor $\gamma^r$.
For $\overline{\mat G}_{\vct\delta}=\mat I_M$, \eqref{eq:prodfac} is the
product of the nonzero eigenvalues of $\Rf$, with geometry factor
$\det(\mat A_{\mathcal O}^{H}\mat A_{\mathcal O})$.
A full-tone event is sufficient for \eqref{eq:prodrankcondition}; the matrix-rank
condition itself is necessary and sufficient and may still hold for some events
with zero entries. If it fails, the event experiences lower rank and the
right-hand determinant vanishes rather than representing the lower-rank coding
factor.
\end{lemma}

\begin{proof}
Set
\begin{equation*}
 \mat X=\overline{\mat G}_{\vct\delta}^{1/2}\mat A_{\mathcal O}
 \mat P_{\mathcal O}^{1/2}.
\end{equation*}

The nonzero eigenvalues of $\mat X\mat X^H$ equal those of
\begin{equation*}
 \mat X^H\mat X
 =\mat P_{\mathcal O}^{1/2}\mat A_{\mathcal O}^{H}
 \overline{\mat G}_{\vct\delta}\mat A_{\mathcal O}
 \mat P_{\mathcal O}^{1/2},
\end{equation*}
an $r\times r$ positive-definite matrix by
\eqref{eq:prodrankcondition}.

Hence
\begin{equation*}
 \prod_{j=1}^{r}\lambda_j^{+}(\mat X\mat X^H)
 =\det(\mat P_{\mathcal O})
 \det(\mat A_{\mathcal O}^{H}\overline{\mat G}_{\vct\delta}
 \mat A_{\mathcal O}),
\end{equation*}
which is \eqref{eq:prodfac}.

Replacing
$\overline{\mat G}_{\vct\delta}$ by
$\gamma\overline{\mat G}_{\vct\delta}$ multiplies the $r\times r$ determinant
by $\gamma^r$.
\end{proof}

On a fixed support and for a fixed event metric, the geometry factor is
common to all profiles, so their eigenvalue-product ratio depends only on
$\prod_{\ell\in\mathcal O}p_u[\ell]$. For fixed total power this product is
parameterized by the \acs{PDP} power-shape efficiency
\begin{equation}
  \kappa\;\triangleq\;\frac{\big(\prod_{\ell\in\mathcal O}p_u[\ell]\big)^{1/r}}
  {r^{-1}\sum_{\ell\in\mathcal O}p_u[\ell]}\in(0,1],
  \qquad r=L_{\mathrm{occ}},
  \label{eq:shapeeff}
\end{equation}
the geometric-to-arithmetic-mean ratio ($\kappa=1$ iff flat, by \ac{AMGM}).

\begin{proof}[Proof of Corollary~\ref{cor:flat}]
(i) By \eqref{eq:rankscoped}, $\rank(\Rf)=L_{\mathrm{occ}}\le W$,
with equality exactly at full-window occupancy.
(ii) Lemma~\ref{lem:prod} factors the nonzero-eigenvalue product into
\begin{equation*}
 \det(\mat A_{\mathcal O}^{H}
 \overline{\mat G}_{\vct\delta}\mat A_{\mathcal O})
 \prod_{\ell\in\mathcal O}p_u[\ell].
\end{equation*}

The determinant is fixed by the support and event.
By \acs{AMGM} under $\sum_{\ell}p_u[\ell]=\Pi$, the product $\prod_\ell p_u[\ell]$ is
maximal iff all $p_u[\ell]$ are equal. (The eigenvalues of $\Rf$ are not
themselves equalized; the geometry factor is a fixed, generally sub-maximal
constant, so the statement is about the shape factor only.)
\end{proof}

\begin{figure}[t]
\centering
\includegraphics[width=\columnwidth]{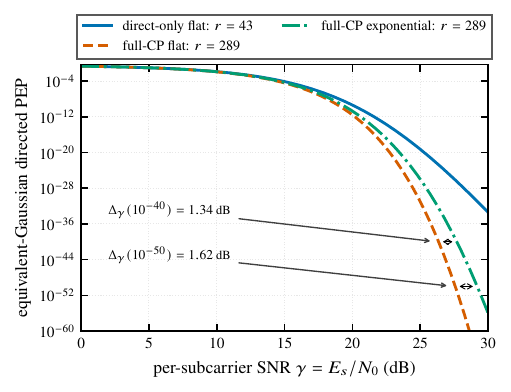}
\caption{Exact equivalent-Gaussian directed-\acs{PEP} benchmark under the common \acs{NR} baseline, shown
against the per-subcarrier \acs{SNR} $\gamma=E_s/N_0$.  The
$r=43$ direct-only support and $r=289=W$ full-\acs{CP} support expose the support-rank
effect; the two $r=289$ profiles isolate the fixed-support power-shape effect.
Horizontal arrows join the exact full-support curves at equal \acs{PEP}; left-side
callouts report gaps of 1.34 dB at $10^{-40}$ and 1.62 dB at $10^{-50}$.
Their 5.19-dB limiting value is approached only at extremely low \acs{PEP}.}
\label{fig:thm2-gaussian-pep}
\end{figure}

To visualize both claims of Corollary~\ref{cor:flat} under its equivalent-Gaussian
benchmark, Fig.~\ref{fig:thm2-gaussian-pep} separates the support-driven \acs{PEP}
exponent from the fixed-support power-shape offset and its finite-\acs{SNR} onset;
neither conclusion is transferred to the physical cascaded channel.

The figure uses the same \acs{NR} baseline as
Figs.~\ref{fig:thm1-incremental-variance}--\ref{fig:thm2-covariance-modes}:
$N=4096$, $M=3276$
allocated subcarriers, and $W=289$ \acs{CP}-feasible delay bins, with
$\overline{\mat G}_{\vct\delta}=\mat I_M/M$, a scaled version of the reference
$\overline{\mat G}_{\vct\delta}=\mat I_M$ that only shifts the \acs{SNR} axis by
$10\log_{10}M$~dB.  The
choice $r=43$ is the direct-link occupied-support width used in
the preceding figures and represents the no-repeater baseline; $r=289=W$ is
the full-\acs{CP}-window case that attains the ceiling in Corollary~\ref{cor:flat}(i).
A 43-bin flat profile is compared with flat and exponential profiles on all
289 bins.  The exponential factor $a=0.97956$ (25.83-dB endpoint power range)
gives the limiting prediction
$10\log_{10}(1/\kappa_{\rm exp})=5.19$ dB.  All three curves are exact
evaluations of \eqref{eq:pepgaussian}.  Full support changes the eventual
Gaussian exponent from 43 to 289.  On
the same full support the exponent is unchanged.  The horizontal double-headed
arrows join the two exact full-support curves at equal \acs{PEP}.  With
$\Delta_\gamma(p)\triangleq\gamma_{\rm exp}(p)-\gamma_{\rm flat}(p)$, the
finite-\acs{SNR} gaps are $\Delta_\gamma(10^{-40})=1.34$ dB and
$\Delta_\gamma(10^{-50})=1.62$ dB. Their growth toward the 5.19-dB
shape-factor prediction is slow, so the limiting offset is not a practical
finite-\acs{SNR} approximation in the displayed range. Indeed, the
contiguous 3276-tone allocation
makes the weakest modes of the 289-column partial-\acs{DFT} matrix very small, so the
finite-\acs{SNR} transition to the all-mode asymptote is slow.
The comparison therefore separates two conclusions: support controls the
attainable Gaussian exponent, while power shape controls an asymptotic coding
offset whose finite-\acs{SNR} onset can be delayed by ill-conditioned modes.

\subsection{Fixed-Support Flat and Exponential \acsp{PDP}}
\label{sec:case}

We compare two canonical power profiles on the same $L$ contiguous occupied
taps. Table~\ref{tab:separation} separates support-controlled covariance rank,
the fixed-support coding factor, finite-\acs{SNR} eigenvalue conditioning, and the
unresolved physical cascaded-Rayleigh exponent. For
a fixed support, fixed total power, and fixed event metric, Lemma~\ref{lem:prod}
shows that the nonzero-eigenvalue-product ratio of profiles 1 and 2 is
$(\kappa_1/\kappa_2)^r$. The corresponding horizontal high-\acs{SNR} offset is
$10\log_{10}(\kappa_1/\kappa_2)$~dB.

\begin{table}[t]
\caption{What the case study separates. ``Valid conclusion'' is the only claim
made for each row.}
\label{tab:separation}
\centering
\footnotesize
\begin{tabular}{@{}>{\raggedright\arraybackslash}p{2.55cm}>{\raggedright\arraybackslash}p{2.4cm}>{\raggedright\arraybackslash}p{2.55cm}@{}}
\toprule
\textbf{Quantity} & \textbf{Controlled by} & \textbf{Valid conclusion} \\
\midrule
Covariance rank & occupied support & same for flat/exp under Asm.~\ref{as:us} \\
Fixed-support coding factor & powers + fixed geometry/metric & flat optimal when $r\le M$ \\
Eigenvalue conditioning & \acs{PDP} + \acs{DFT} geometry & must be computed \\
True cascaded-Rayleigh diversity & hop variables + signaling & not set by rank/support \\
\bottomrule
\end{tabular}
\end{table}

\subsubsection{Case A: equal-power (flat) \acs{PDP}}
Fix a common total power $\Pi$. Here $p_u[\ell]=\Pi/L$ for
$\ell=0,\dots,L-1$, so the normalized profile is $p[\ell]=1/L$ (a discrete
equal-power \acs{PDP}). $\rank(\Rf)=L$, and by
\eqref{eq:shapeeff} $\kappa_{\mathrm{flat}}=1$: the flat profile maximizes the
fixed-support coding-gain factor (Corollary~\ref{cor:flat}(ii)).

\subsubsection{Case B: exponential \acs{PDP}}
Here $p_u[\ell]=\Pi(1-a)a^{\ell}/(1-a^L)$ with decay
$a=e^{-T_s/\tau_{0}}\in(0,1)$
(input decay constant $\tau_0$, not the \acs{RMS} spread of the finite truncated law)
for $\ell=0,\dots,L-1$; the normalized profile is the truncated geometric law
$p[\ell]=\frac{1-a}{1-a^{L}}\,a^{\ell}$. On the same $L$-bin support,
$\rank(\Rf)=L$ for both profiles, i.e., identical covariance rank. They differ
in the fixed-support coding-gain factor. The exponential profile has
$\kappa_{\mathrm{exp}}<1$, with closed form
\begin{equation}
  \kappa_{\mathrm{exp}}=\frac{L(1-a)}{1-a^{L}}\;a^{(L-1)/2}.
  \label{eq:kappa_exp}
\end{equation}

Under the Gaussian benchmark the flat-to-exponential eigenvalue-product
ratio is $\kappa_{\mathrm{exp}}^{-L}$, corresponding to a fixed horizontal high-\acs{SNR} offset of
$10\log_{10}(1/\kappa_{\mathrm{exp}})$~dB in the eigenvalue-product/\ac{MGF} reference,
not a universal code-independent coding-gain penalty.

\begin{figure}[t]
\centering
\includegraphics[width=\columnwidth]{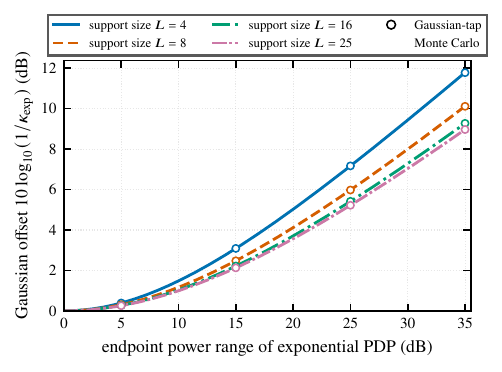}
\caption{Fixed-support Gaussian coding-offset penalty of an exponential \acs{PDP}
versus its dynamic range.  Rank is unchanged along every curve.  The general
$\kappa$ result applies to arbitrary positive \acsp{PDP}, whereas this dynamic-range
mapping is exponential-family-specific and is not a universal physical-channel
coding gain.  Curves are \eqref{eq:kappa_exp}; open circles estimate $\kappa$
from 100 batches of 5000 Gaussian-tap snapshots.}
\label{fig:thm2-shape-penalty}
\end{figure}

To isolate Corollary~\ref{cor:flat}(ii) from any support-rank change,
Fig.~\ref{fig:thm2-shape-penalty} holds support fixed and shows the Gaussian
coding-offset penalty growing from zero as the power profile becomes imbalanced.
Endpoint dynamic range determines the
displayed mapping only within this exponential family; the general result is
controlled by $\kappa$. The Monte Carlo estimates check convergence of the
sampled tap powers to \eqref{eq:kappa_exp}, rather than physical-link error
performance.

\subsubsection{Effective rank and the finite-\acs{SNR} onset}
The two profiles also differ in when the modes activate. For a fixed
event, we use the normalized Gaussian \acs{PEP}/\acs{MGF} surrogate
$\widetilde P_{\mathrm{PEP}}\propto\prod_i(1+\gamma\eta_i)^{-1}$; relative to the \acs{ML} Chernoff
form in Lemma~\ref{lem:eig}, this absorbs the common factor $1/4$ into the \acs{SNR}
axis. Its local slope is
\begin{equation}
  d_{\mathrm{loc}}(\gamma)\triangleq
  -\frac{d\log\widetilde P_{\mathrm{PEP}}(\gamma)}{d\log\gamma}
  =\sum_{i=1}^{r}\frac{\gamma\eta_i}{1+\gamma\eta_i}
  \approx\#\{i:\gamma\eta_i\gtrsim1\},
  \label{eq:effrank}
\end{equation}
a smooth approximation to the number of eigenvalues above the noise floor $1/\gamma$. We call this sum the effective rank.

This is the local slope of the \acs{MGF}/Chernoff surrogate, not an exact
pairwise error probability. Here the $\eta_i$ are event-dependent eigenvalues of
the covariance weighted by $\overline{\mat G}_{\vct\delta}$; covariance-only
comparisons correspond to the explicitly chosen reference
$\overline{\mat G}_{\vct\delta}=\mat I_M$, not a consequence of white
noise. The \acs{PDP} shape and the partial-\acs{DFT} geometry jointly determine the
conditioning and therefore how quickly $d_{\mathrm{loc}}$ approaches its
covariance-rank upper bound.

\section{Expected Frequency-Covariance Rank under Random Delay Support}
\label{sec:thm3}

Theorem~\ref{thm:2} fixes the occupied support. In a deployment the repeater
delays are induced by geometry and processing latency. When the network cannot
control each repeater delay precisely, the occupied support, and hence the
covariance rank, is random. We give a general per-tap coverage identity for the
expected support, including a fixed direct branch, and specialize it to the physical
\acs{CP}-feasible non-wrapping interval model. Throughout, $n$ counts repeaters;
the model includes the direct branch, indexed by $i=0$, while no-direct comparisons are
labeled explicitly. Because the mean alone does not describe what a single
deployment receives, Remarks~\ref{rem:worst} and~\ref{rem:tail} complement it with
the worst admissible placement and with lower-tail guarantees obtained from the
variance.

\subsection{Master coverage identity}
Let $\mathcal D\subseteq\{0,\dots,W-1\}$ be the deterministic direct-path support,
and let $\mathcal B_1,\dots,\mathcal B_n$ be \acs{IID} repeater supports independent
of the direct branch. Because $\mathcal B_1,\dots,\mathcal B_n$ are independent
and identically distributed, define the per-repeater coverage probability of
delay bin $b$ as
\begin{equation*}
  \pi_b\triangleq\Pr(b\in\mathcal B_1)
  =\Pr(b\in\mathcal B_r),\qquad r=1,\dots,n.
\end{equation*}
Here $\mathcal B_1$ is an arbitrary representative repeater support; equality
across $r$ follows from the identical-distribution assumption.

The occupied set is
$\mathcal O_n=\mathcal D\cup\bigcup_{r=1}^{n}\mathcal B_r$.

\begin{theorem}[Expected occupied support with a fixed direct branch]\label{thm:3}
Under the support model above and Assumption~\ref{as:cp},
\begin{equation}
  \E[|\mathcal O_n|]
  =|\mathcal D|+\sum_{b\notin\mathcal D}\big[\,1-(1-\pi_b)^{n}\,\big].
  \label{eq:thm3}
\end{equation}

If repeaters are sited by an independent spatial deployment process, e.g., a
homogeneous Poisson point process, their count
over a service region can be modeled as
$K_R\sim\mathrm{Poisson}(\lambda)$, where $\lambda$ is the mean number of
repeaters in the region. Taking $K_R$ independent of the \acs{IID}
support sequence gives
\begin{equation}
  \E[|\mathcal O_{K_R}|]
  =|\mathcal D|+\sum_{b\notin\mathcal D}\big(1-e^{-\lambda\pi_b}\big).
  \label{eq:thm3_poisson}
\end{equation}

These are expected occupied-tap counts. If Assumption~\ref{as:us} holds conditional on each deployment and
the allocation is contiguous with $|\mathcal O|\le W\le M$, the
fixed-count and Poisson expressions in \eqref{eq:thm3} and
\eqref{eq:thm3_poisson}, respectively, also equal the corresponding expected
ranks of the per-deployment frequency covariance matrices.
\end{theorem}

\begin{proof}
Write $|\mathcal O_n|=\sum_{b=0}^{W-1}\ind\{b\in\mathcal O_n\}$. For $b\in\mathcal
D$ the indicator is $1$ (contributing $|\mathcal D|$). For $b\notin\mathcal D$, $b$
is missed by all repeaters iff each of the $n$ independent supports misses it.
Thus
\begin{align}
  \Pr\!\left(b\notin\bigcup_{r=1}^{n}\mathcal B_r\right)
  &=\prod_{r=1}^{n}\Pr(b\notin\mathcal B_r)
    =(1-\pi_b)^n,\\
  \Pr\!\left(b\in\bigcup_{r=1}^{n}\mathcal B_r\right)
  &=1-(1-\pi_b)^n.
\end{align}

Linearity of expectation gives \eqref{eq:thm3}. For the Poisson case, condition
on the independent count $K_R$ and use
$\E[z^{K_R}]=e^{-\lambda(1-z)}$ at $z=1-\pi_b$, giving
$\E[(1-\pi_b)^{K_R}]=e^{-\lambda\pi_b}$ and hence \eqref{eq:thm3_poisson}.
\end{proof}

\subsection{Exact \acs{CP}-feasible non-wrapping interval corollary}
Assumption~\ref{as:cp} excludes delay support beyond the \acs{CP} rather than mapping it
back to the beginning of the delay window. For common branch width $w$, the
\acs{CP}-feasible processing delays are therefore
\begin{equation}
  \tau_r\in\{0,\dots,L_{\mathrm{CP}}-w+1\}
  =\{0,\dots,W-w\},
  \label{eq:validstarts}
\end{equation}
giving $K=W-w+1$ feasible starts. We assume each repeater independently
selects a start uniformly from this set.

The repeater support is
$\mathcal B_r=\{\tau_r,\dots,\tau_r+w-1\}$, and the number of starts
covering bin $b$ is
\begin{equation}
  c_b=\max\!\big\{0,\;\min(b,W-w)-\max(0,b-w+1)+1\big\},
  \label{eq:cb}
\end{equation}
so $\pi_b=c_b/K$.

Substitution into \eqref{eq:thm3} and
\eqref{eq:thm3_poisson} gives
\begin{align}
  \E[|\mathcal O_n|]
  &=|\mathcal D|+\sum_{b\notin\mathcal D}
    \left[1-\left(1-\frac{c_b}{K}\right)^n\right],
  \label{eq:thm3_interval}\\
  \E[|\mathcal O_{K_R}|]
  &=|\mathcal D|+\sum_{b\notin\mathcal D}
    \left(1-e^{-\lambda c_b/K}\right).
  \label{eq:thm3_interval_poisson}
\end{align}

Edge bins have smaller $c_b$ and hence lower coverage. A run that would extend
past bin $W-1$ is outside the assumed \acs{CP}-feasible regime.

\begin{figure}[t]
\centering
\includegraphics[width=\columnwidth]{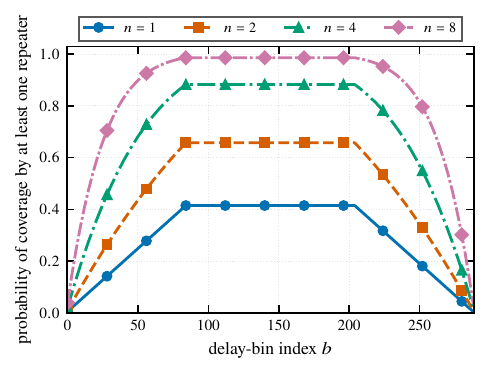}
\caption{Exact probability that a bin is covered by at least one repeater under
\acs{CP}-feasible non-wrapping starts.  Every realization uses rectangular 85-bin
repeater supports, but their uniformly random starts yield edge-light ensemble
coverage; the concave ramps for $n>1$ follow from the probability of a union.
The deterministic direct support is not shown because it does not change the
repeater-only curves.}
\label{fig:thm3-edge-coverage}
\end{figure}

To expose the binwise mechanism underlying Theorem~\ref{thm:3},
Fig.~\ref{fig:thm3-edge-coverage} shows how random non-wrapping starts produce
edge-light coverage and thereby delay full occupancy of the \acs{CP} window.

The figure uses $W=289$, repeater-support width $w=85$, and fixed direct support
$\mathcal D=\{0,\ldots,42\}$.  Each individual repeater support is a rectangular
window, but averaging over uniformly random non-wrapping starts convolves that
rectangle with the start distribution and produces a trapezoidal one-repeater
coverage law.  For $n>1$, the union probability $1-(1-c_b/K)^n$ produces the
concave edge ramps; the curvature does not represent a nonrectangular
realization.  In particular, bin 43
is covered by only 44 of the $K=205$ valid starts, whereas an interior bin is
covered by 85 starts; its probability therefore cannot equal the interior
plateau.  The deterministic direct support does not alter these repeater-start
counts.  The direct support is therefore omitted from this repeater-only figure. Coverage probability is also not expected
tap power: overlaps can deposit multiple branch contributions.

\begin{remark}[Deployment variance]\label{rem:concentration}
For the non-wrapping model, let $S_b$ be the subset of the $K$ valid starts whose
width-$w$ support covers $b$, and let $U_{bb'}=S_b\cup S_{b'}$. Then
$|S_b|=c_b$. Define the one-repeater miss probabilities
$q_b=1-c_b/K$ and $q_{bb'}=1-|U_{bb'}|/K$. The pairwise-indicator identity then
gives the exact variance
\begin{equation}
  \Var(|\mathcal O_n|)
  =\sum_{b,b'\notin\mathcal D}
  \left(q_{bb'}^n-q_b^n q_{b'}^n\right),
  \label{eq:occvar}
\end{equation}
because one repeater misses both bins iff its start lies outside $U_{bb'}$.
\end{remark}

\begin{figure}[t]
\centering
\includegraphics[width=\columnwidth]{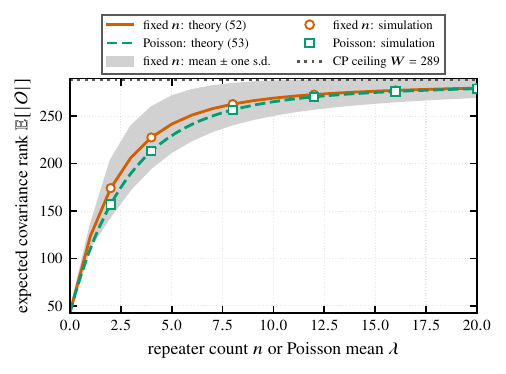}
\caption{The solid and dashed theoretical curves evaluate
\eqref{eq:thm3_interval} and \eqref{eq:thm3_interval_poisson}, respectively.
Open circles and squares are Monte Carlo estimates using $50{,}000$ deployments
per point; error bars are 95\% confidence intervals and mostly lie within the markers. The
shaded band is fixed-count deployment variability from \eqref{eq:occvar}, not
estimator uncertainty. The ordinate equals expected algebraic covariance rank
under Theorem~\ref{thm:3}, not a diversity exponent.}
\label{fig:thm3-expected-rank}
\end{figure}

At the deployment level, Fig.~\ref{fig:thm3-expected-rank} shows the resulting
diminishing returns in covariance modes, slower saturation under count
uncertainty, and fixed-count variability before the \acs{CP}-window ceiling.

The figure evaluates \eqref{eq:thm3_interval}--\eqref{eq:occvar} for the same
non-wrapping model.
The fixed-count and Poisson curves use $n=\lambda$ on the horizontal axis; count
uncertainty makes the Poisson mean approach the ceiling more slowly.  The shaded
region is the exact fixed-$n$ deployment mean plus or minus one standard
deviation from \eqref{eq:occvar}, clipped only at the physical bounds
$|\mathcal D|$ and $W$.  Sparse open markers independently estimate the two
means from $50{,}000$ deployments per point with seed 20260731 and separate
fixed-count and Poisson random streams.  Their thin error bars are empirical
95\% confidence intervals for the estimated means and are distinct from the
fixed-count deployment-variability band.  Neither the band nor the ordinate is
an error-probability diversity exponent.  For example, a fixed count of four repeaters gives a mean rank of
$227.60$, whereas a Poisson count of mean four gives $212.99$; by twenty fixed
repeaters the mean is about $279.66$ out of $289$.  The diminishing returns
quantify the value of predictable count and delay control before saturation,
without identifying the rank with a physical cascaded-channel error exponent.

\begin{remark}[What random arrivals do and do not give]\label{rem:randflat}
The frequency-covariance rank is controlled by the occupied support
(Theorem~\ref{thm:2}); the fixed-support coding gain by the per-bin
power shape (Corollary~\ref{cor:flat}(ii)). Random repeater arrivals fill
the support and hence raise the expected covariance rank (Theorem~\ref{thm:3}). They
do not, by themselves, make the \acs{PDP} equal-power: overlapping arrivals
generally deposit unequal power (under identical equal-power deposits, a bin
covered by $k$ branches carries $k$ times a singly-covered bin's power). Under
the \acs{CP}-feasible non-wrapping interval model, the per-repeater coverage probability
is the edge-dependent ratio $c_b/K$ in \eqref{eq:cb}. With identical equal-power
deposits over each run, increasing the number of repeaters concentrates the
aggregate repeater profile around that edge-light shape rather than a uniform
one; a common nonuniform branch shape remains edge-dependent as well. A
nonuniform fixed direct contribution adds another obstruction to exact flatness
at finite repeater count and whenever its normalized power fraction remains
nonzero. Thus ``flat window-filling \acs{PDP}'' is a designed limit, not a consequence
of random \acs{CP}-feasible arrivals.
\end{remark}

\begin{remark}[Mean rank versus worst admissible placement]\label{rem:worst}
Theorem~\ref{thm:3} reports $\E[|\mathcal O_n|]$. Under Assumption~\ref{as:us}, the mean per-deployment rank
equals this quantity because $|\mathcal O_n|\le W\le M$, and it measures a typical
deployment. Under the Gaussian benchmark and a code attaining the rank for every
placement, however, the high-\acs{SNR} slope after averaging over placements is set by
the slowest-decaying admissible placement, which can be found by enumerating the
finite start set. With a mandatory direct support, the worst placement has all
repeaters sharing a common admissible start $s$ and rank
$\min_s|\mathcal D\cup\mathcal B(s)|$. This distinction concerns only the
Gaussian benchmark; the physical cascaded-Rayleigh exponent is not derived.
\end{remark}

\begin{remark}[Practical meaning of the mean rank and lower-tail guarantees]\label{rem:tail}
The mean $\E[|\mathcal O_n|]$ is a planning metric: it is the number of
covariance modes that a network operator can expect per site when repeater delays
are not individually controlled, averaged over sites. It does not guarantee what
any single deployment receives. Per-deployment reliability is governed instead by
the lower tail $\Pr(|\mathcal O_n|\le m)$, and the high-\acs{SNR} slope of the
placement-averaged Gaussian benchmark by the worst admissible placement
(Remark~\ref{rem:worst}). The results above already bound the space between these
two extremes. Write $\mu_n=\E[|\mathcal O_n|]$ and
$\sigma_n^2=\Var(|\mathcal O_n|)$, the latter given by \eqref{eq:occvar} for the
non-wrapping model.
\begin{enumerate}
\item[(a)] \emph{Deterministic floor.} For $n\ge1$, every realization satisfies
$|\mathcal O_n|\ge\min_s|\mathcal D\cup\mathcal B(s)|\ge\max(|\mathcal D|,w)$; for a
Poisson count, the floor is $|\mathcal D|$ because $K_R=0$ with probability
$e^{-\lambda}$.
\item[(b)] \emph{Lower-tail bound from mean and variance.} By Cantelli's
inequality, for every $t>0$,
$\Pr(|\mathcal O_n|\le\mu_n-t)\le\sigma_n^2/(\sigma_n^2+t^2)$.
\item[(c)] \emph{Full-window shortfall.} The shortfall $W-|\mathcal O_n|\ge0$ has
mean $\sum_{b\notin\mathcal D}(1-\pi_b)^n$ by \eqref{eq:thm3}, so Markov's
inequality gives
$\Pr(W-|\mathcal O_n|\ge m)\le m^{-1}\sum_{b\notin\mathcal D}(1-\pi_b)^n$ for
$m\ge1$. In particular, under Assumption~\ref{as:us},
$\Pr(\rank(\Rf)<W)\le\sum_{b\notin\mathcal D}(1-\pi_b)^n$.
\end{enumerate}
In the setting of Fig.~\ref{fig:thm3-expected-rank} with $n=4$, $\mu_4=227.60$ and
$\sigma_4=31.77$. Choosing $t=3\sigma_4$ in (b) guarantees $|\mathcal O_4|>132$
with probability at least $0.9$, whereas the worst admissible placement in (a)
gives only $\max(|\mathcal D|,w)=85$. For $n=20$ the same bound yields
$|\mathcal O_{20}|>251$ with probability at least $0.9$ ($\mu_{20}=279.66$,
$\sigma_{20}=9.34$). The mean should therefore be read together with
\eqref{eq:occvar}: the variance turns the expected support into a lower-tail
guarantee and quantifies how far typical deployments lie above the worst case.
Sharper tail bounds, e.g., from the exact distribution of the number of uncovered
bins via inclusion--exclusion over the finite start set, are possible but are not
pursued here.
\end{remark}

\begin{remark}[Algebraic versus effective rank]
Here $w$ counts the algebraic support of a cascade; under the
cascaded-Rayleigh boundary of Section~\ref{sec:dr}, edge bins carry little power and
the mean finite-\acs{SNR} effective rank can be well below $\E[|\mathcal O_n|]$. Thus \eqref{eq:thm3} is
an expected algebraic covariance rank, not an operational diversity
exponent.
\end{remark}

\section{Limitations and Physical-Channel Boundary}
\label{sec:discussion}

\subsection{Physical cascaded-Rayleigh boundary}
\label{sec:dr}
The Gaussian rank--determinant benchmark does not apply directly to the exact
two-hop cascade. Although a length-$L_1$ by length-$L_2$ convolution can occupy
$L_1+L_2-1$ delay taps, each tap
$h_{c,r}[\ell]=\sum_m h_{\mathrm{UR},r}[m]h_{\mathrm{RG},r}[\ell-m]$
is generally a sum of products. The delay taps can be uncorrelated under
Remark~\ref{rem:cascadeus}, but they remain statistically dependent and
non-Gaussian in general; an interior tap is not a scalar double-Rayleigh
variable. In frequency, however,
$H_{c,r,k}=H_{\mathrm{UR},r,k}H_{\mathrm{RG},r,k}$. If the two hop responses are
independent zero-mean proper complex Gaussian vectors, each fixed-$k$ repeater coefficient
is a scalar product channel with double-Rayleigh amplitude
\cite{Salo2006}, although coefficients across $k$ are generally correlated.
Consequently, the number of occupied convolution taps does not by itself
determine the physical-channel error exponent. We do not derive that exponent
for either an isolated multi-tap cascade or the direct-plus-multiple-repeater
link. Error-probability attainability is therefore stated only for the
equivalent-Gaussian reference.

\subsection{Beyond the uncorrelated integer-tap model}
Inter-tap correlation and implementation impairments can substantially change
eigenvalue conditioning and finite-\acs{SNR} mode usability. Outside the \acs{US} model,
occupied-support cardinality no longer determines covariance rank, and the
strict support criterion in Theorem~\ref{thm:2}(iii) need not hold. An
independent positive-semidefinite covariance contribution cannot reduce rank,
but a strict increase must be checked from the resulting covariance itself.
Fractional delays require a pulse-shaped continuous-time or oversampled model,
whose consequences are summarized in Remark~\ref{rem:fracdelay},
while channel-estimation error affects the receiver's estimated channel and
operational performance rather than necessarily changing the physical channel
covariance. Repeater noise, synchronization, fractional-delay pulse shaping, and
channel estimation remain outside the present model.

\begin{remark}[Which conclusions survive fractional delays]\label{rem:fracdelay}
The integer-delay and \acs{US} assumptions are essential to the exact form of
Theorems~\ref{thm:2} and~\ref{thm:3}, but not to their qualitative message.
Consider $P$ propagation paths (direct and through all repeaters) with arbitrary,
not necessarily integer, delays $\tau_p\in[0,L_{\mathrm{CP}}T_s]$ and zero-mean gains
$c_p$ that are uncorrelated across paths, $\E[c_pc_q^*]=\Omega_p\delta[p-q]$ with
$\Omega_p>0$; that is, \acs{US} holds at the path level. With an end-to-end pulse whose
spectrum $G_k$ is nonzero on $\mathcal S$, and $\Delta f=1/(NT_s)$,
\begin{equation*}
  h_k=G_k\sum_{p=1}^{P}c_p\,z_p^{k},\qquad
  z_p\triangleq e^{-j2\pi\tau_p/(NT_s)},\qquad k\in\mathcal S.
\end{equation*}
\begin{enumerate}
\item[(a)] \emph{Theorem~\ref{thm:1} carries over.} Parts~(i)--(ii) are identities
for mixtures of delay distributions and hold verbatim for continuous-delay
\acsp{PDP}. Parts~(iii)--(iv) depend only on the delay characteristic function and
hold for the continuous-delay \acs{PDP} after dividing out $G_k$.
For constant $|G_k|$ over $\mathcal S$, this correction leaves the
correlation magnitude unchanged.
\item[(b)] \emph{The rank formula carries over with distinct delays in place of
occupied taps.} Because $L_{\mathrm{CP}}<N$, distinct delays give distinct nodes
$z_p$, so the steering matrix $[z_p^{k}]_{k\in\mathcal S,p}$ is a scaled
distinct-node Vandermonde matrix. The argument of Theorem~\ref{thm:2}(ii) then
gives $\rank(\Rf)=\min(M,P_{\mathrm d})$, where $P_{\mathrm d}$ is the number of
distinct path delays. The strict-increase condition of Theorem~\ref{thm:2}(iii)
requires a new distinct delay and $P_{\mathrm d}<M$ before its arrival.
\item[(c)] \emph{The \acs{CP} ceiling becomes effective rather than algebraic.}
Delays are no longer confined to $W$ grid points, so $P_{\mathrm d}$, and hence
the algebraic rank, may exceed $W$ (up to $M$). The additional modes, however, are
weak. All steering vectors with delays in $[0,WT_s)$ lie, up to a small residual,
in a subspace of dimension about $(WT_s)(M\Delta f)=WM/N$. This is the
discrete prolate spheroidal concentration of time- and band-limited
sequences~\cite{Slepian1978}, and it is the same mechanism that produces the knee
near $(M/N)L_{\mathrm{occ}}$ in Fig.~\ref{fig:thm2-covariance-modes}. Paths
separated by much less than the delay resolution $NT_s/M$ therefore contribute
almost a single usable mode. The \acs{CP} window thus keeps limiting the number of
well-conditioned modes, but no longer limits the algebraic rank.
\item[(d)] \emph{Sampled-tap \acs{US} fails.} A fractional-delay path leaks into
several sampled taps with fully correlated coefficients, so $\Ch$ is not diagonal
and Theorem~\ref{thm:2}(ii) must not be applied to the sampled taps directly. The
path-level form in (b) replaces it; Theorem~\ref{thm:2}(i) still holds. Pulse tails
outside the \acs{CP} additionally cause residual \acs{ISI}/\acs{ICI}, which is not
modeled here.
\item[(e)] \emph{Theorem~\ref{thm:3} becomes a resolution-cell count.} With
jointly absolutely continuous delays, all delays are distinct almost surely, so
for fixed $P$ the algebraic rank equals $\min(M,P)$ almost surely and
carries little practical information. The coverage identity \eqref{eq:thm3},
however, still applies to \acs{IID} repeater supports on a finite partition of the delay window with fixed direct support. Applied to cells of width about $NT_s/M$, it gives the expected
number of occupied resolution cells, a proxy for the effective rather than the
algebraic rank.
\end{enumerate}
Consequently, the integer-delay results are exact for the sampled-grid model.
Under fractional delays, the delay-spread results remain valid, and the
occupied-support results remain indicative of the number of usable modes.
Quantifying the effective rank under fractional delays is left for future work.
\end{remark}

\section{Conclusion}
\label{sec:conclusion}
An in-band full-duplex repeater is a delayed active scatterer with power amplification. At fixed total average received power,
its useful frequency-domain effect is therefore structural: a suitably delayed
branch reshapes the \acs{PDP} and can fill previously empty delay taps. The resulting
\acs{RMS} delay spread sets the local coherence bandwidth. Under \acs{US}, the number of
occupied taps is exactly the available
frequency-covariance rank, $L_{\mathrm{occ}}\le W\le M$, so every newly filled tap
adds one mode that an appropriately designed waveform can exploit. For random
deployments, the fixed-count and Poisson coverage formulas quantify how quickly
those modes become available while respecting the physical non-wrapping \acs{CP}
constraint. For a fixed repeater count, the variance yields lower-tail guarantees that complement the
worst admissible placement.

For a fixed support and an error event attaining its full rank, equal tap power maximizes the Gaussian
eigenvalue-product factor, whereas unequal power changes the coding gain
without changing covariance rank. This power-shape result is separate from both
the support-controlled rank and the delay-spread-controlled local correlation.

The equivalent-Gaussian rank--determinant result shows when the covariance rank
is achieved as an error-probability diversity order; the exact
cascaded-Rayleigh exponent of the physical direct-plus-repeater link remains open.
Repeater noise, synchronization, fractional-delay pulse shaping, and channel
estimation are the main next steps toward a link-level deployment model; for
fractional delays, the rank formula survives with distinct path delays in place of
occupied taps, whereas the \acs{CP} window becomes an effective, rather than
algebraic, ceiling.


\end{document}